\documentclass[pra, amsmath, amssymb, superscriptaddress,reprint]{revtex4-1}
\usepackage{pstricks}
\usepackage{color}
\usepackage{amsmath,amssymb}
\usepackage{epsfig}
\usepackage{graphicx}
\usepackage{subcaption}
\usepackage{dcolumn}
\usepackage{bbold}
\usepackage{natbib}
\usepackage{datetime}
\usepackage{textcomp}
\usepackage{bm}
\usepackage{color}
\usepackage{amsfonts}
\usepackage{blindtext}
\usepackage[utf8]{inputenc}
\usepackage{float}
\usepackage{physics}
\usepackage{braket}
\usepackage{docmute}

\RequirePackage[normalem]{ulem} 
\RequirePackage{color}\definecolor{RED}{rgb}{1,0,0}\definecolor{BLUE}{rgb}{0,0,1} 
\providecommand{\DIFaddbegin}{} 
\providecommand{\DIFaddend}{} 
\providecommand{\DIFdelbegin}{} 
\providecommand{\DIFdelend}{} 
\providecommand{\DIFaddbeginFL}{} 
\providecommand{\DIFaddendFL}{} 
\providecommand{\DIFdelbeginFL}{} 
\providecommand{\DIFdelendFL}{} 
\newcommand{\DIFscaledelfig}{0.5}
\RequirePackage{settobox} 
\RequirePackage{letltxmacro} 
\newsavebox{\DIFdelgraphicsbox} 
\newlength{\DIFdelgraphicswidth} 
\newlength{\DIFdelgraphicsheight} 
\LetLtxMacro{\DIFOincludegraphics}{\includegraphics} 
\newcommand{\DIFaddincludegraphics}[2][]{{\color{blue}\fbox{\DIFOincludegraphics[#1]{#2}}}} 
\newcommand{\DIFdelincludegraphics}[2][]{
\sbox{\DIFdelgraphicsbox}{\DIFOincludegraphics[#1]{#2}}
\settoboxwidth{\DIFdelgraphicswidth}{\DIFdelgraphicsbox} 
\settoboxtotalheight{\DIFdelgraphicsheight}{\DIFdelgraphicsbox} 
\scalebox{\DIFscaledelfig}{
\parbox[b]{\DIFdelgraphicswidth}{\usebox{\DIFdelgraphicsbox}\\[-\baselineskip] \rule{\DIFdelgraphicswidth}{0em}}\llap{\resizebox{\DIFdelgraphicswidth}{\DIFdelgraphicsheight}{
\setlength{\unitlength}{\DIFdelgraphicswidth}
\begin{picture}(1,1)
\thicklines\linethickness{2pt} 
{\color[rgb]{1,0,0}\put(0,0){\framebox(1,1){}}}
{\color[rgb]{1,0,0}\put(0,0){\line( 1,1){1}}}
{\color[rgb]{1,0,0}\put(0,1){\line(1,-1){1}}}
\end{picture}
}\hspace*{3pt}}} 
} 
\LetLtxMacro{\DIFOaddbegin}{\DIFaddbegin} 
\LetLtxMacro{\DIFOaddend}{\DIFaddend} 
\LetLtxMacro{\DIFOdelbegin}{\DIFdelbegin} 
\LetLtxMacro{\DIFOdelend}{\DIFdelend} 
\DeclareRobustCommand{\DIFaddbegin}{\DIFOaddbegin \let\includegraphics\DIFaddincludegraphics} 
\DeclareRobustCommand{\DIFaddend}{\DIFOaddend \let\includegraphics\DIFOincludegraphics} 
\DeclareRobustCommand{\DIFdelbegin}{\DIFOdelbegin \let\includegraphics\DIFdelincludegraphics} 
\DeclareRobustCommand{\DIFdelend}{\DIFOaddend \let\includegraphics\DIFOincludegraphics} 
\LetLtxMacro{\DIFOaddbeginFL}{\DIFaddbeginFL} 
\LetLtxMacro{\DIFOaddendFL}{\DIFaddendFL} 
\LetLtxMacro{\DIFOdelbeginFL}{\DIFdelbeginFL} 
\LetLtxMacro{\DIFOdelendFL}{\DIFdelendFL} 
\DeclareRobustCommand{\DIFaddbeginFL}{\DIFOaddbeginFL \let\includegraphics\DIFaddincludegraphics} 
\DeclareRobustCommand{\DIFaddendFL}{\DIFOaddendFL \let\includegraphics\DIFOincludegraphics} 
\DeclareRobustCommand{\DIFdelbeginFL}{\DIFOdelbeginFL \let\includegraphics\DIFdelincludegraphics} 
\DeclareRobustCommand{\DIFdelendFL}{\DIFOaddendFL \let\includegraphics\DIFOincludegraphics} 
\makeatletter 
\let\sout@orig\sout 
\renewcommand{\sout}[1]{\ifmmode\text{\sout@orig{\ensuremath{#1}}}\else\sout@orig{#1}\fi} 
\makeatother 
\RequirePackage{listings} 
\RequirePackage{color} 
\lstdefinelanguage{DIFcode}{ 
  moredelim=[il][\color{red}\sout]{\%DIF\ <\ }, 
  moredelim=[il][\color{blue}\uwave]{\%DIF\ >\ } 
} 
\lstdefinestyle{DIFverbatimstyle}{ 
	language=DIFcode, 
	basicstyle=\ttfamily, 
	columns=fullflexible, 
	keepspaces=true 
} 
\lstnewenvironment{DIFverbatim}{\lstset{style=DIFverbatimstyle}}{} 
\lstnewenvironment{DIFverbatim*}{\lstset{style=DIFverbatimstyle,showspaces=true}}{} 
\begin{document}

\title{Exact and Efficient Quantum Circuits for Complex-Parameterized Fermionic Excitations}
\author{Moeko Harada}
\email{moekoharada-15@g.ecc.u-tokyo.ac.jp}
\affiliation{Graduate School of Engineering, The University of Tokyo, 7-3-1 Hongo, Bunkyo-ku, Tokyo 113-8656, Japan}
\affiliation{Institute for Theoretical Physics, TU Wien, Wiedner Hauptstraße 8-10/136, 1040 Vienna, Austria}
\author{Haifeng Lang}
\affiliation{Graduate School of Engineering, The University of Tokyo, 7-3-1 Hongo, Bunkyo-ku, Tokyo 113-8656, Japan}
\author{Hiromichi Hayashi}
\affiliation{Graduate School of Engineering, The University of Tokyo, 7-3-1 Hongo, Bunkyo-ku, Tokyo 113-8656, Japan}
\author{Erik I. Tellgren}
\affiliation{Hylleraas Centre for Quantum Molecular Sciences, Department of Chemistry, University of Oslo, 0315 Oslo, Norway}
\author{Takeshi Sato}
\email[Contact author: ]{sato@atto.t.u-tokyo.ac.jp}
\affiliation{Graduate School of Engineering, The University of Tokyo, 7-3-1 Hongo, Bunkyo-ku, Tokyo 113-8656, Japan}
\affiliation{Photon Science Center, Graduate School of Engineering, The University of Tokyo, 7-3-1 Hongo, Bunkyo-ku, Tokyo 113-8656, Japan}
\affiliation{Research Institute for Photon Science and Laser Technology, The University of Tokyo, 7-3-1 Hongo, Bunkyo-ku, Tokyo 113-0033, Japan}

\begin{abstract}
Complex-valued Hamiltonians and wave functions arise naturally in quantum chemistry, particularly in the presence of external magnetic fields, spin--orbit coupling, and time-dependent dynamics. Their treatment on quantum computers requires quantum circuits capable of implementing complex-parameterized fermionic transformations. We present an exact circuit construction for individual exponentiated skew-Hermitian operators of the form $\mathcal{U}_A(\tau)=\exp[\tau\hat A-\tau^*\hat A^\dagger]$, when a Hermitian operator $\hat N$ satisfying $[\hat N,\hat A]=\hat A$ exists. By writing $\tau=\theta e^{i\lambda}$ in polar form, the complex phase is transferred to unitary conjugations generated by $\hat N$, while the magnitude is implemented using the corresponding real-parameter circuit. For fermionic single and double excitations, these conjugations reduce to local $R_z$ rotations under the Jordan--Wigner transformation, enabling an exact implementation of each complex-parameterized excitation unitary  without an inner Trotter approximation and with nearly the same logical circuit depth as the real-parameter case.
Applied to a complex-parameterized UCCSD ansatz in VQE calculations for BH in a magnetic field, the proposed implementation closely reproduces the FCI energy and kinetic angular momentum, with an energy accuracy comparable to CCSD. For an H$_6$ ring, the proposed polar-factorized implementation preserves orbital-phase invariance under molecular-orbital rephasing, whereas the Trotterized implementation introduces an artificial dependence on the orbital-phase convention. The underlying polar factorization also admits a straightforward extension to non-unitary transformations.
\end{abstract}

\maketitle
\section{Introduction}\label{sec:intro}

Exact classical computation of many-electron wavefunctions faces the challenge of exponentially increasing computational cost with particle number. Quantum computers, in principle, can enable polynomial-time simulation for important classes of quantum systems, making them promising tools for quantum chemistry~\cite{Aspuruguzik2005,Whitfield2011,Reiher2017,Cao2019,McArdle2020,Bauer2020,Feynman1982,Lloyd1996,Abrams1997,Ortiz2001,Kassal2008,Georgescu2014}.
In gate-based quantum computing, coherent state transformations are realized by unitary operations~\cite{Barenco1995,Tacchino2020,Cerezo2021,Bharti2022}, which form the basis of many leading computational approaches~\cite{Peruzzo2014,OMalley2016,Kandala2017,Motta2022}. Such unitaries can be naturally constructed as exponentials of skew-Hermitian operators~\cite{Helgaker2000,Romero2019,Anand2022,Tilly2022}, making their efficient circuit implementations important building blocks for practical quantum algorithms~\cite{Miessen2023,Chien2026,Yordanov2020,Magoulas2023}. 

A prominent example of skew-Hermitian generators arises from fermionic excitation unitaries in Unitary Coupled Cluster (UCC) ansatzes~\cite{Romero2019,Anand2022}, which are widely used in Variational Quantum Eigensolver (VQE) calculations~\cite{Peruzzo2014,OMalley2016,Kandala2017,Tilly2022}. Since many molecular electronic-structure problems admit real-valued representations, circuit constructions for these excitation unitaries have largely focused on real-valued amplitudes, and efficient implementations have been developed for this case~\cite{Yordanov2020,Magoulas2023}. For real amplitudes, the skew-Hermitian generator takes the form
$\theta(\hat A-\hat A^\dagger)$, with $\theta\in\mathbb{R}$. 

The restriction to real parameters, however, is not sufficient for many physically relevant problems. Complex-valued representations naturally arise in electronic-structure calculations in external magnetic fields~\cite{Stopkowicz2015,Reiher2015,Culpitt2023,Grazioli2025} and in systems with significant spin--orbit coupling~\cite{Ganyushin2013,Liu2021,Reiher2015}. Periodic electronic-structure calculations can likewise require complex-valued orbitals and wave functions~\cite{Lin2001,Annaberdiyev2024}. Moreover, real-time quantum dynamics generally involves complex-valued wave functions and time-dependent amplitudes~\cite{Huber2011,Kvaal2012,Sato2018,Pathak2020a,Pathak2020b,Pathak2021,Ofstad2023,Lang2024,Lang2026,Wang2025}. Treating these problems on quantum computers therefore requires quantum-circuit implementations capable of treating skew-Hermitian generators with complex-valued coefficients, giving rise to unitary transformations of the form
\begin{align}
    \mathcal{U}_A(\tau)=\exp[\tau\hat{A}-\tau^{*}\hat{A}^{\dagger}], \qquad \tau=\theta e^{i\lambda}\in\mathbb{C}, 
    \label{eq:complex_skew_hermitian_op}
\end{align}
where $\tau^*$ denotes the complex conjugate of $\tau$,
$\theta=|\tau|\ge0$, and $0\le\lambda<2\pi$. For real $\tau$, Eq.~\eqref{eq:complex_skew_hermitian_op}
recovers the conventional real-parameter unitary.

Circuit constructions for such complex-valued operators have been investigated in several quantum-computing contexts. For example, complex excitation amplitudes have been considered in UCC calculations for periodic systems and molecular systems in strong magnetic fields~\cite{Gujarati2023,Manrique2021,Culpitt2023}. Complex-parameterized operations also arise in orbital and basis transformations, where elementary Givens rotations are commonly used to decompose basis changes~\cite{Kivlichan2018}, and quantum circuits for complex Givens rotations have also been developed~\cite{Zhu2025}. Fermionic Hamiltonian simulation with complex one- and two-electron integrals has also been investigated~\cite{Kaldenbach2026}. These developments have largely been formulated within their respective algorithmic contexts, motivating a common circuit framework that captures their shared algebraic structure.

In this work, we formulate a unified and exact circuit construction for a class of unitary operators in Eq.~\eqref{eq:complex_skew_hermitian_op}
for which there exists a Hermitian operator $\hat{N}$ satisfying $[\hat{N},\hat{A}]=\hat{A}$.
This provides an exact extension of existing real-parameter circuit constructions to complex parameters without an inner Trotter approximation or a phase-dependent modification of the core circuit.
Here and throughout, ``exact'' refers to the realization of each complex-parameterized excitation unitary, namely, to the absence of an inner Trotter approximation.

As representative demonstrations, we construct and numerically validate the resulting circuits for fermionic single- and double-excitation operators and apply them to complex-parameterized UCC Singles and Doubles (UCCSD) calculations for two molecular systems in external magnetic fields: the boron monohydride (BH) molecule and the H$_6$ ring. The BH calculation demonstrates the applicability of the method to magnetic-field-dependent electronic structure, while the H$_6$ calculation shows that the proposed implementation preserves orbital-phase invariance under arbitrary molecular-orbital rephasing, in contrast to the conventional Trotterized implementation.

The remainder of this manuscript is organized as follows. Section~\ref{sec:theory_new} presents the general formulation of the proposed method and derives the corresponding circuit constructions for complex-parameterized fermionic excitations. Section~\ref{sec:application_BH} demonstrates its use in UCCSD-based VQE calculations of the BH molecule in an external magnetic field. Section~\ref{sec:application_H6} examines orbital-phase robustness for the H$_6$ ring through a comparison with the conventional Trotterized implementation. Finally, Section~\ref{sec:summary} summarizes the main conclusions and outlines possible directions for future work.

\section{Theory}\label{sec:theory_new}

We first formulate an exact decomposition for a general class of complex-parameterized exponentiated skew-Hermitian operators defined in Eq.~\eqref{eq:complex_skew_hermitian_op}.
Writing the complex parameter in polar form as $\tau=\theta e^{i\lambda}$, with $\theta=|\tau|\ge 0$ and $0\le\lambda<2\pi$, gives 
\begin{align}
    \mathcal{U}_{A}(\tau)
    = \exp\left[\theta\left(e^{i\lambda}\hat A-e^{-i\lambda}\hat A^\dagger\right)\right].
    \label{eq:polar_parameterized_complex_unitary}
\end{align}
Suppose that there exists a Hermitian operator $\hat N$ satisfying
\begin{align}
    \label{eq:general_phase_commutator}
    [\hat N,\hat A]=\hat A.
\end{align}
Using the Hadamard lemma~\cite{Anand2022},
\begin{align*}
    e^{i\lambda\hat N}\hat A e^{-i\lambda\hat N}
    &=
    \hat A
    + [i\lambda\hat N,\hat A]
    + \frac{1}{2!}
      [i\lambda\hat N,[i\lambda\hat N,\hat A]]
    + \cdots.
\end{align*}
Since $[\hat N,\hat A]=\hat A$, the nested commutators satisfy
\begin{align}
    [i\lambda\hat N,\hat A] &= i\lambda\hat A, \nonumber \\
    [i\lambda\hat N,[i\lambda\hat N,\hat A]]
    &= (i\lambda)^2\hat A, \nonumber
\end{align}
and, in general,
\begin{align*}
    \underbrace{
    [i\lambda\hat N,[i\lambda\hat N,\cdots
    [i\lambda\hat N}_{m\ {\rm times}},\hat A]\cdots]]
    =
    (i\lambda)^m\hat A.
\end{align*}
Therefore,
\begin{align}
    e^{i\lambda\hat N}\hat A e^{-i\lambda\hat N}
    = e^{i\lambda}\hat A.
    \label{eq:general_phase_transformation}
\end{align}
Similarly, taking the Hermitian conjugate of Eq.~\eqref{eq:general_phase_commutator} gives
$[\hat N,\hat A^\dagger]=-\hat A^\dagger$, and the same
expansion yields
\begin{align}
    e^{i\lambda\hat N}\hat A^\dagger e^{-i\lambda\hat N}
    = e^{-i\lambda}\hat A^\dagger.
    \label{eq:general_phase_transformation_conj}
\end{align}
Substituting Eqs.~\eqref{eq:general_phase_transformation} and~\eqref{eq:general_phase_transformation_conj} into Eq.~\eqref{eq:polar_parameterized_complex_unitary}, and using the generic identity $e^{U \Omega U^{-1}} = U e^{\Omega} U^{-1}$, yields
\begin{align}
    \label{eq:general_exact_decomposition}
    \mathcal{U}_{A}(\tau)
    &= \exp\left[e^{i\lambda\hat N} \theta(\hat A-\hat A^\dagger) e^{-i\lambda\hat N}\right] \nonumber\\
    &= e^{i\lambda\hat N}
    \exp[\theta(\hat A-\hat A^\dagger)]
    e^{-i\lambda\hat N}.
\end{align}
Eq.~\eqref{eq:general_exact_decomposition} is the central identity used throughout this work. It separates the magnitude and phase of the complex parameter: the magnitude $\theta$ is implemented by the corresponding real-parameter unitary, while the phase $\lambda$ is transferred to unitary transformations generated by $\hat N$. In this work, we refer to this identity as the \emph{polar factorization}, because it is induced by the polar representation of the scalar parameter $\tau$. This terminology does not refer to the standard matrix or operator polar decomposition into unitary and positive-semidefinite factors.
Since the polar factorization follows from an exact algebraic identity, it introduces no product-formula approximation within an individual excitation unitary. We note that the underlying algebraic identity is not
restricted to skew-Hermitian generators. Under the same commutator condition, it more generally yields
\begin{align*}
    \exp[\tau\hat A+\eta\tau^*\hat A^\dagger]= e^{i\lambda\hat N}
    \exp[\theta(\hat A+\eta\hat A^\dagger)]
    e^{-i\lambda\hat N}\,,
\end{align*}
where $\eta\in\mathbb{R}$. In particular, $\eta=-1$
recovers Eq.~\eqref{eq:general_exact_decomposition},
while $\eta=0$ and $\eta=1$ yield non-unitary
transformations relevant to conventional coupled-cluster
theory and imaginary-time evolution, respectively. This extension provides a general algebraic framework
for incorporating complex parameters into quantum
circuits for non-unitary fermionic transformations,
including non-unitary basis transformations~\cite{Zhu2025}.

In the following, we focus on fermionic single- and double-excitation operators, for which $\hat N$ can be chosen as a local particle-number operator, $\hat n_i \equiv \hat a_i^\dagger \hat a_i$, where $\hat a_i^\dagger$ and $\hat a_i$ denote the fermionic creation and annihilation operators, respectively. This makes the general decomposition particularly suitable for quantum-circuit implementation, as the associated phase transformations reduce to local single-qubit rotations under the Jordan--Wigner mapping.
More generally, Eq.~\eqref{eq:general_phase_commutator} is also satisfied by other fermionic transformations; for example, a complex Givens rotation with $\hat A=\hat a_p^\dagger\hat a_q$ admits the choice $\hat N=\hat n_p$.

\subsection{Conventional Trotterized Circuit Implementation via Real--Imaginary Decomposition}
\label{subsec:yordanov_circuit}

The complex-parameterized single- and double-excitation unitaries, which serve as elementary building blocks of a UCCSD ansatz, are defined as follows:
\begin{gather}
    \label{eq:single-excitation_complex}
    \mathcal{U}^{(sf)}_{ki}(\tau)
    = \exp[\tau \hat a_k^\dagger \hat a_i - \tau^* \hat a_i^\dagger \hat a_k]\\
    \label{eq:double-excitation_complex}
    \mathcal{U}^{(df)}_{klij}(\tau)
    = \exp[\tau \hat a_k^\dagger \hat a_l^\dagger \hat a_i \hat a_j - \tau^* \hat a_i^\dagger \hat a_j^\dagger \hat a_k \hat a_l].
\end{gather}
Throughout this work, we assume $i\neq k$ for single excitations and $i\neq j$, $k\neq l$, and $\{i,j\}\cap\{k,l\}=\varnothing$ for double excitations.
These unitaries generate rotations in the subspaces associated with the corresponding single and double excitations, $i \xrightarrow{} k$ and $(i,j)\xrightarrow{}(k,l)$, respectively.

In the conventional implementation of complex-parameterized excitation unitaries, the complex parameter $\tau$ is decomposed into its real and imaginary parts, $\tau = \theta_1 + i\theta_2$.
Accordingly, the anti-Hermitian generators in Eqs.~\eqref{eq:single-excitation_complex} and~\eqref{eq:double-excitation_complex} can be written as follows:
\begin{align}
\label{eq:tki-def}
\mathcal{T}_i^k(\theta_1, \theta_2) &:= \theta_1 (\hat a_k^\dagger\hat a_i -\hat a_i^\dagger\hat a_k)  +i\theta_2 (\hat a_k^\dagger\hat a_i +\hat a_i^\dagger\hat a_k)\\
\label{eq:tklij-def}
\mathcal{T}_{ij}^{kl}(\theta_1, \theta_2) &:= \theta_1 (\hat a_k^\dagger\hat a_l^\dagger\hat a_i\hat a_j -\hat a_i^\dagger\hat a_j^\dagger\hat a_k\hat a_l) \nonumber \\
    &\qquad +i\theta_2 (\hat a_k^\dagger\hat a_l^\dagger\hat a_i\hat a_j +
   \hat a_i^\dagger\hat a_j^\dagger\hat a_k\hat a_l),
\end{align}
with \(\mathcal{U}^{(sf)}_{ki}(\tau)=e^{\mathcal{T}_i^k(\theta_1,\theta_2)}\) and
\(\mathcal{U}^{(df)}_{klij}(\tau)=e^{\mathcal{T}_{ij}^{kl}(\theta_1,\theta_2)}\).

Since the two terms in the generators in Eqs.~\eqref{eq:tki-def} and~\eqref{eq:tklij-def} do not commute, a common approach approximates the full unitary using Trotter decomposition~\cite{Manrique2021, Gujarati2023}.
For clarity, we focus on the single-excitation case below; the same procedure applies to the double-excitation case.

Here, we adopt a first-order Trotter decomposition, where the single excitation unitary is approximated as $\mathcal{U}^{(sf)}_{ki}(\tau) \approx U^{(sf)}_{ki}(\theta_1) V^{(sf)}_{ki}(\theta_2)$, where
\begin{align}
    U^{(sf)}_{ki}(\theta_1) &:= \exp[\theta_1 (\hat a_k^\dagger \hat a_i - \hat a_i^\dagger \hat a_k)], \label{eq:u_single_def} \\
    V^{(sf)}_{ki}(\theta_2) &:= \exp[i\theta_2 (\hat a_k^\dagger \hat a_i + \hat a_i^\dagger \hat a_k)].
    \label{eq:v_single_def}
\end{align}

When these unitaries are mapped to quantum circuits via the Jordan--Wigner transformation, they yield Pauli strings with nonlocal $Z$ strings. Implementing these strings requires long chains of CNOT gates, leading to substantial two-qubit gate overhead~\cite{Romero2019} (see Appendix~\ref{app:appendixA} for details). Following Yordanov \textit{et al.}~\cite{Yordanov2020}, we refer to this repeated CNOT structure as a CNOT ladder.
Yordanov \textit{et al.} developed efficient circuits for real-parameterized single and double excitation unitaries, significantly reducing the number of CNOT ladders while retaining the conventional linear scaling. This construction can be directly applied to the real-parameter factor $U^{(sf)}_{ki}(\theta_1)$.

\begin{figure}[H]
    \centering
    \begin{subfigure}{\linewidth}
        \centering
        \vspace{0.2cm}
        \includegraphics[width=\linewidth]{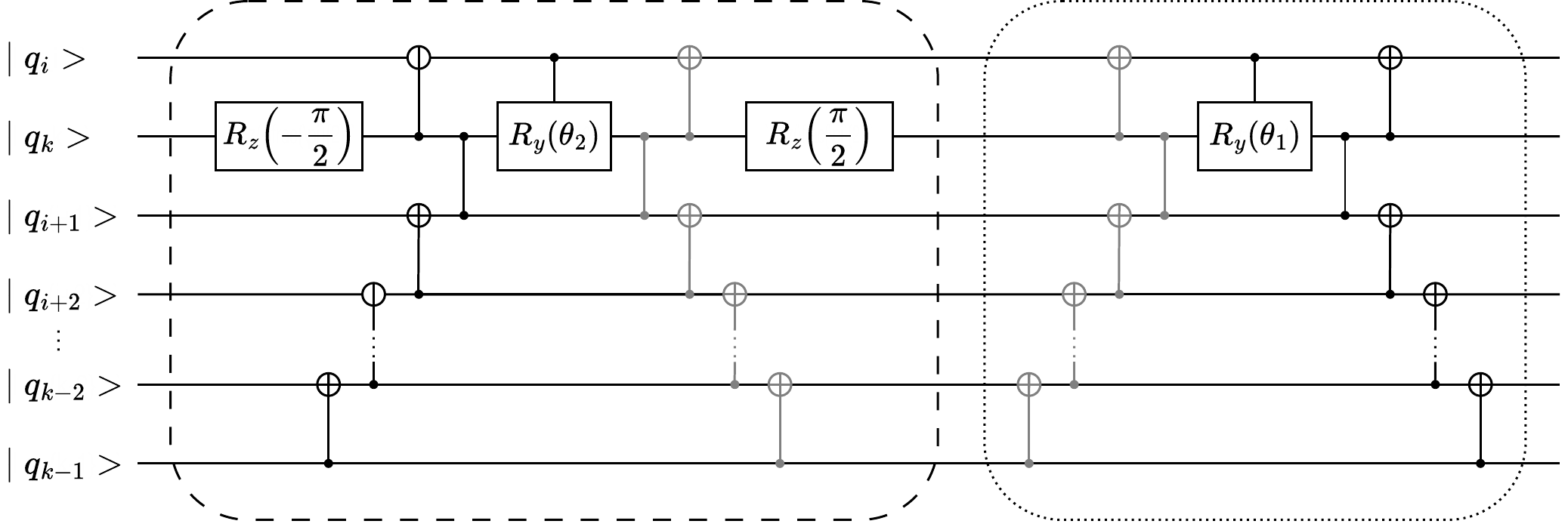}
        \caption{Single excitation unitary.}
        \label{fig:qc_yordanov_single_general}
    \end{subfigure}
    \vspace{0.5cm}
    \begin{subfigure}{\linewidth}
        \centering
        \vspace{0.2cm}
        \includegraphics[width=\linewidth]{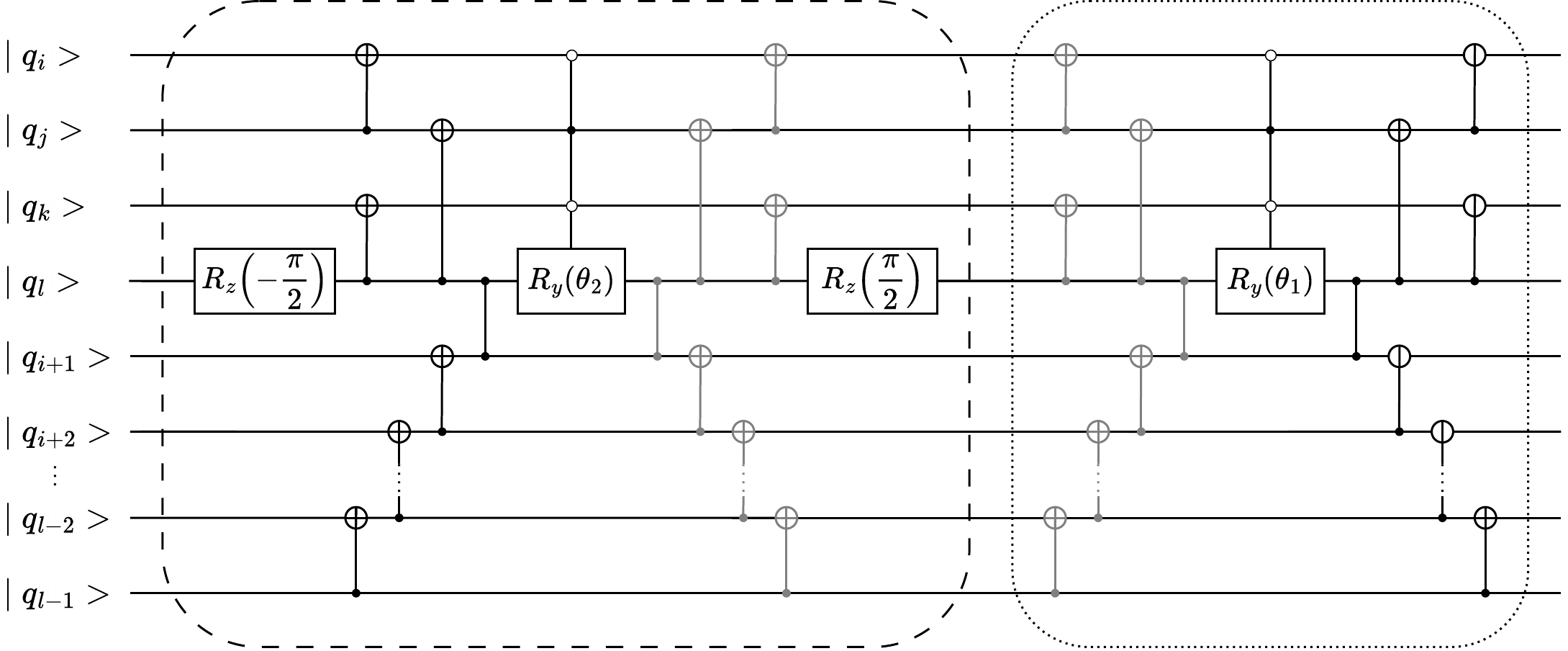}
        \caption{Double excitation unitary.}
        \label{fig:qc_yordanov_double_general}
    \end{subfigure}
    \vspace{0.5cm}
    \caption{First-order Trotterized circuit implementations of complex-parameterized (a) single and (b) double excitation unitaries. The real-parameterized factor $U$ (enclosed by dotted lines) is implemented using the Yordanov \textit{et al.} construction, while the imaginary-parameterized factor $V$ (dashed lines) utilizes the same core real-parameter circuit sandwiched by local phase gates.The gray CNOT gates cancel pairwise after commuting the intervening $R_z(\pi/2)$ rotation through the adjacent CNOT sequences and can therefore be omitted in the optimized circuit.}
    \label{fig:qc_yordanov_single_double}
\end{figure}

The imaginary factor $V^{(sf)}_{ki}(\theta_2)$ can also be implemented using the same core circuit. From Eq.~\eqref{eq:general_exact_decomposition} with $\lambda=\pi/2$ and choosing $\hat N=\hat n_k$,
\begin{align}
    \label{eq:imaginary_operator}
    V^{(sf)}_{ki}(\theta_2)
    &= e^{i\frac{\pi}{2}\hat n_k} U^{(sf)}_{ki}(\theta_2) e^{-i\frac{\pi}{2}\hat n_k}.
\end{align}
so that only local phase rotations are required in addition to the Yordanov real-parameter circuit. Consequently, the full Trotterized complex-parameterized excitation unitary can be implemented as shown in Fig.~\ref{fig:qc_yordanov_single_double}.

The shared CNOT ladders and CZ gates, highlighted in gray in Fig.~\ref{fig:qc_yordanov_single_double}, commute with the intervening phase rotation and cancel pairwise, leaving an additional fixed-size controlled-rotation block.
Even after these cancellations, the Trotterized implementation retains a constant CNOT overhead, whereas the polar-factorized implementation requires no additional CNOT gates compared with the corresponding real-parameter circuit. Moreover, an approximation to the exact target unitary remains because of the first-order inner Trotter step.

\subsection{Exact Circuit Implementation via Polar Factorization}
\label{subsec:polar_circuit}

We now apply the polar factorization introduced in Eq.~\eqref{eq:general_exact_decomposition} to the fermionic excitation operators defined in Eqs.~\eqref{eq:single-excitation_complex} and~\eqref{eq:double-excitation_complex}.

Note that fermionic creation and annihilation operators, $\hat a_i^\dagger$ and $\hat a_i$, obey the anticommutation relations:
\begin{align}
    \{\hat a_i, \hat a_j^\dagger\}=\delta_{i,j} \quad {\text{and}} \quad
    \{\hat a_i, \hat a_j\}=\{\hat a_i^\dagger, \hat a_j^\dagger\}=0.
    \label{eq:op-anticommutation}
\end{align}
Using Eq.~\eqref{eq:op-anticommutation}, it can be shown that the particle number operator satisfies the following commutation relations:
\begin{align*}
    [\hat n_i,\hat a_j^\dagger]=\delta_{ij}\hat a_j^\dagger, \quad
    [\hat n_i,\hat a_j]= -\delta_{ij}\hat a_j.
\end{align*}

For the single excitation operator, choosing
$\hat A=\hat a_k^\dagger\hat a_i$ and $\hat N=\hat n_k$, we obtain
\begin{align*}
    [\hat n_k,\hat a_k^\dagger\hat a_i]
    &=[\hat n_k,\hat a_k^\dagger]\hat a_i + \hat a_k^\dagger[\hat n_k,\hat a_i] = \hat a_k^\dagger\hat a_i.
\end{align*}
and hence Eq.~\eqref{eq:general_exact_decomposition} directly yields
\begin{align}
    \label{eq:single-excitation_complex_eUe}
    \mathcal{U}^{(sf)}_{ki}(\tau)
    &= e^{i\lambda\hat n_k}
    U^{(sf)}_{ki}(\theta)
    e^{-i\lambda\hat n_k},
\end{align}
where
\begin{align}
    \label{eq:u_single_real_def}
    U^{(sf)}_{ki}(\theta)
    := \exp[\theta(\hat a_k^\dagger\hat a_i-\hat a_i^\dagger\hat a_k)].
\end{align}
Likewise, for the double excitation operator, one may choose one of the
creation modes as the phase-generating mode. Taking $\hat N=\hat n_l$ gives
\begin{align*}
    [\hat n_l,
    \hat a_k^\dagger\hat a_l^\dagger\hat a_i\hat a_j]
    &=[\hat n_l,\hat a_k^\dagger]\hat a_l^\dagger\hat a_i\hat a_j
    +\hat a_k^\dagger[\hat n_l,\hat a_l^\dagger]\hat a_i\hat a_j
    \nonumber\\
    &\quad+\hat a_k^\dagger\hat a_l^\dagger[\hat n_l,\hat a_i]\hat a_j
    +\hat a_k^\dagger\hat a_l^\dagger\hat a_i[\hat n_l,\hat a_j]
    \nonumber\\
    &=\hat a_k^\dagger\hat a_l^\dagger\hat a_i\hat a_j.
\end{align*}
Thus, the double excitation operator also satisfies
Eq.~\eqref{eq:general_phase_commutator}. Substituting
$\hat A=\hat a_k^\dagger\hat a_l^\dagger\hat a_i\hat a_j$
and $\hat N=\hat n_l$ into
Eq.~\eqref{eq:general_exact_decomposition}, we obtain
\begin{align}
    \label{eq:double-excitation_complex_eUe}
    \mathcal{U}^{(df)}_{klij}(\tau)
    &=e^{i\lambda\hat n_l}
    U^{(df)}_{klij}(\theta)
    e^{-i\lambda\hat n_l}.
\end{align}
where
\begin{align}
    \label{eq:u_double_real_def}
    U^{(df)}_{klij}(\theta)
    := \exp[\theta(\hat a_k^\dagger\hat a_l^\dagger\hat a_i\hat a_j
    -\hat a_i^\dagger\hat a_j^\dagger\hat a_k\hat a_l)].
\end{align}
Both $U^{(sf)}_{ki}(\theta)$ and $U^{(df)}_{klij}(\theta)$ depend only on the magnitude $\theta=|\tau|$ and can be implemented using existing real-parameter excitation circuits.

Under the Jordan--Wigner transformation, the particle number operator is mapped to $\hat n_p=(I-Z_p)/2$. Substituting this into the local phase rotation operator gives
\begin{align*}
    e^{\pm i\lambda\hat n_p}
    =e^{\pm i\lambda/2}e^{\mp i\lambda Z_p/2}.
\end{align*}
When the two phase transformations are applied before and after the real-parameter excitation unitary, their global phases cancel, so that each complex-parameterized excitation can be implemented by sandwiching the corresponding real-parameter circuit between two single-qubit $R_z$ rotations with opposite angles.

\begin{figure}[H]
    \centering
    \begin{subfigure}{\linewidth}
        \centering
        \vspace{0.2cm}
        \includegraphics[width=\linewidth]{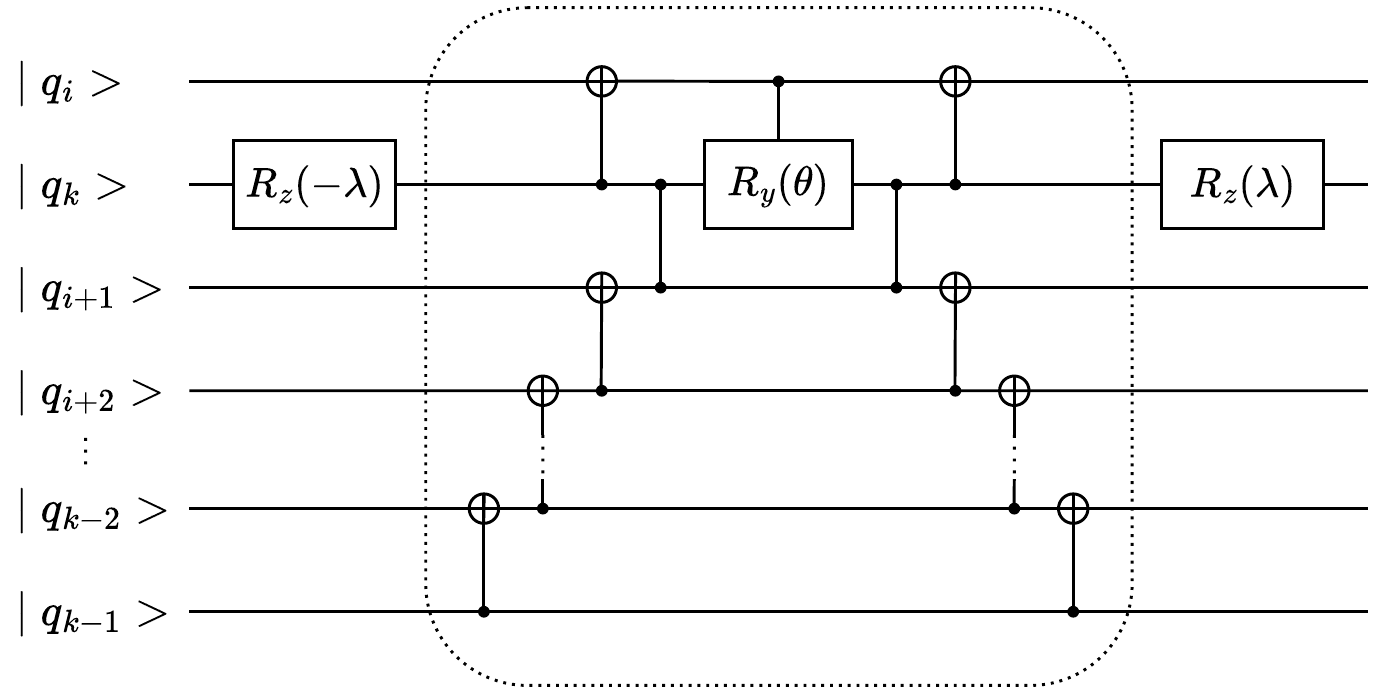}
        \vspace{0.2cm}
        \caption{Single excitation operator.}
        \label{fig:qc_mcRy_single_general_explicit}
    \end{subfigure}
    \vspace{0.5cm}
    \begin{subfigure}{\linewidth}
        \centering
        \vspace{0.2cm}
        \includegraphics[width=\linewidth]{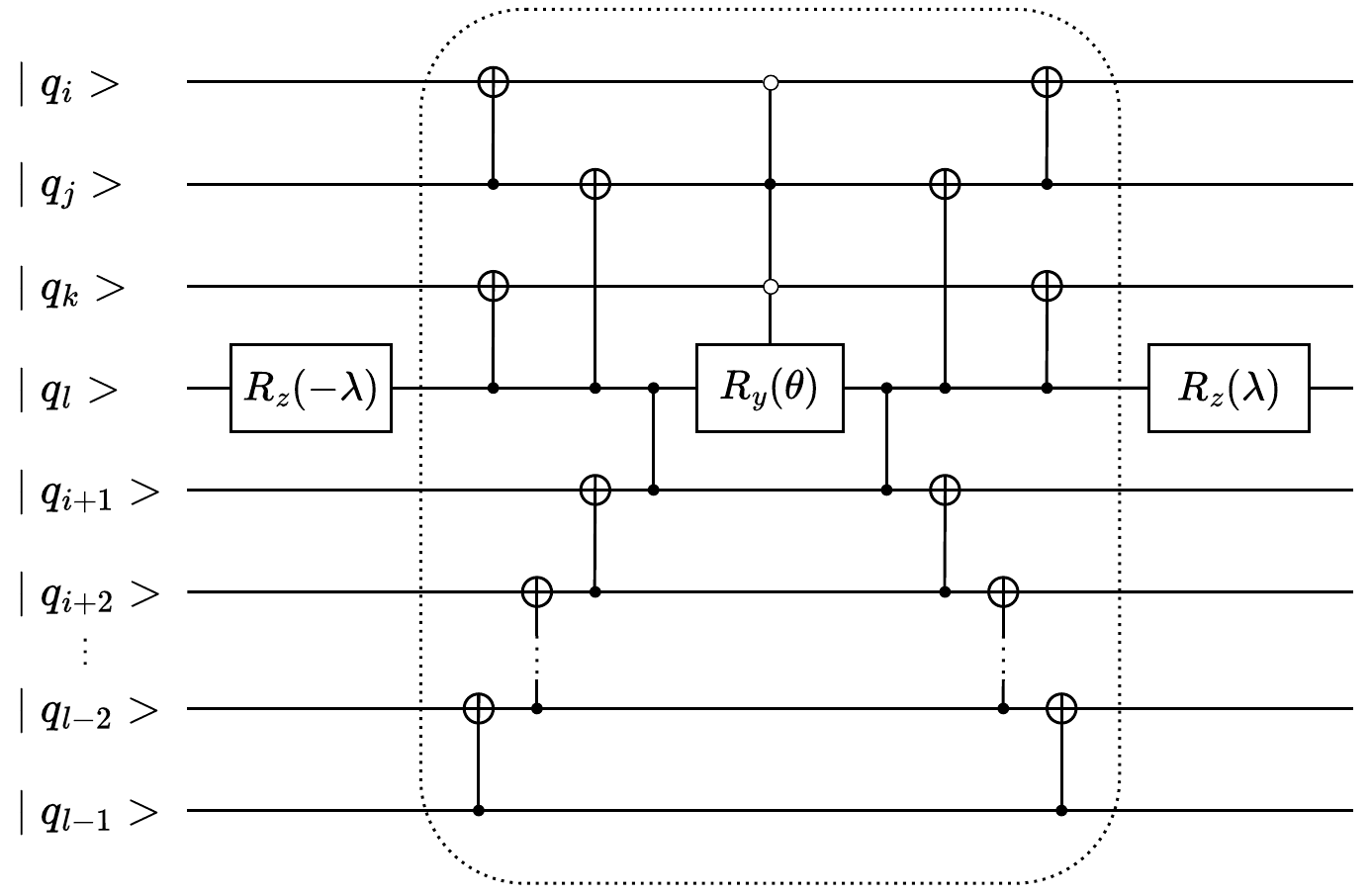}
        \vspace{0.2cm}
        \caption{Double excitation operator.}
        \label{fig:qc_mcRy_double_general_explicit}
    \end{subfigure}
    \vspace{0.5cm}
    \caption{Polar-factorized circuit implementations of complex-parameterized (a) single and (b) double excitation unitaries. In both panels, the real-parameterized factor $U$ (enclosed by dotted lines) is implemented using the Yordanov \textit{et al.} construction~\cite{Yordanov2020} and is sandwiched between two local phase rotations.}
    \label{fig:qc_mcRy_single_double}
\end{figure}

Applying the efficient real-parameter excitation circuits proposed in~\cite{Yordanov2020} to $U^{(sf)}_{ki}(\theta)$ and $U^{(df)}_{klij}(\theta)$, the full polar-factorized complex-parameterized excitation unitaries can be implemented as shown in Fig.~\ref{fig:qc_mcRy_single_double}.

The comparison between Figs.~\ref{fig:qc_yordanov_single_double} and~\ref{fig:qc_mcRy_single_double} highlights two advantages of the polar-factorized implementation. First, the complex-parameterized excitation can be implemented using only one real-parameter excitation circuit together with two local $R_z$ rotations, resulting in a logical circuit depth nearly identical to that of the corresponding real-parameter implementation. Second, because the construction follows directly from the exact identity in Eq.~\eqref{eq:general_exact_decomposition}, it introduces no inner product-formula approximation within each complex-parameterized excitation unitary.

\subsection{Operation-Fidelity Analysis}
\label{subsec:numerical_validation}



We next compare the operator-level accuracy of the polar-factorized and first-order Trotterized implementations using the operation fidelity $F_{\mathrm{op}}$, defined as the squared magnitude of the normalized Hilbert--Schmidt overlap between the implemented and exact excitation unitaries.
The analysis considers the single excitation $0_\alpha\rightarrow2_\alpha$ and the double excitation $(0_\alpha,0_\beta)\rightarrow(2_\alpha,2_\beta)$ over the full Fock space of ten spin orbitals.

The unitary operators are block diagonal. Choosing the phases of the basis states to absorb fermionic signs, and writing $\theta_1=\theta\cos\lambda$ and $\theta_2=\theta\sin\lambda$, the nontrivial $2\times2$ blocks of the Trotterized and exact unitaries are
\begin{align*}
    &U_{\mathrm{Trotter}}^{(2)}=
    \begin{pmatrix}
    \cos\theta_1 & -\sin\theta_1 \\
    \sin\theta_1 & \cos\theta_1
    \end{pmatrix}
    \begin{pmatrix}
    \cos\theta_2 & i\sin\theta_2 \\
    i\sin\theta_2 & \cos\theta_2
    \end{pmatrix}, \\
    &U_{\mathrm{exact}}^{(2)}=
    \begin{pmatrix}
    \cos\theta & -e^{-i\lambda}\sin\theta \\
    e^{i\lambda}\sin\theta & \cos\theta
    \end{pmatrix}.
\end{align*}
The Fock space has dimension $d=2^{10}$ and the unitaries can be organized into $d/2=512$ two-dimensional blocks, of which $M=256$ are nontrivial for a single excitation and $M=64$ for a double excitation. Defining $g=\frac{1}{2}\operatorname{Tr}[(U_{\mathrm{impl}}^{(2)})^\dagger U_{\mathrm{exact}}^{(2)}]$ for each nontrivial block, the operation fidelity is
\begin{align*}
    F_{\mathrm{op}}
    &= \frac{1}{d^2} \left| \sum_{b=1}^{d/2}
    \operatorname{Tr}\!\left( U_{\mathrm{impl},b}^{\dagger} U_{\mathrm{exact},b} \right)
    \right|^2 \\
    &= \frac{\left|2(512-M)+2Mg\right|^2}{1024^2}.
\end{align*}
Substituting the corresponding values of $M$, we obtain
\begin{align*}
    F_{\mathrm{op}} =
    \begin{cases}
        (1+g)^2/4, & \text{single excitation},\\
        (7+g)^2/64, & \text{double excitation}.
    \end{cases}
\end{align*}
Here, $U_{\mathrm{impl}}^{(2)}=U_{\mathrm{Trotter}}^{(2)}$ for the Trotterized implementation, while $U_{\mathrm{impl}}^{(2)}=U_{\mathrm{exact}}^{(2)}$ and hence $g=1$ for the polar-factorized implementation.

\begin{figure}[H]
    \centering
    \includegraphics[width=\linewidth]{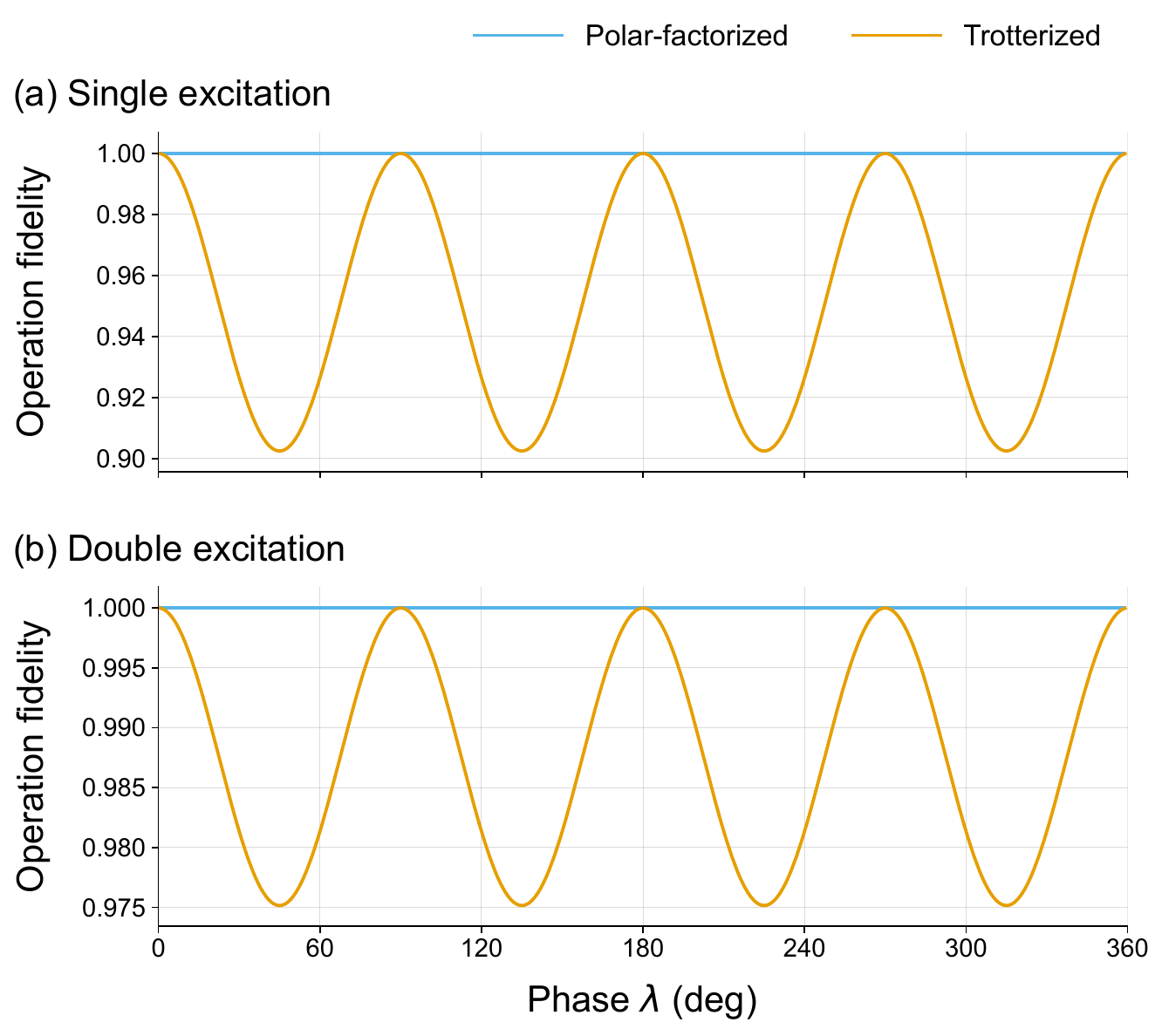}
    \caption{Operation fidelity of the complex-parameterized excitation circuits as a function of the phase of the complex parameter for (a) single and (b) double excitations.
    The proposed polar-factorized implementation maintains unit fidelity over the entire phase range, whereas the first-order Trotterized implementation exhibits a phase-dependent deviation from the exact target unitary.}
    \label{fig:operation_fidelity}
\end{figure}

Figure~\ref{fig:operation_fidelity} shows the resulting fidelities as a function of the complex phase $\lambda$ over the range $0\leq\lambda\leq2\pi$, with the magnitude fixed at $|\tau|=1$.

The Trotter error in the Trotterized implementation vanishes at specific phases where the complex parameter reduces to a purely real or purely imaginary contribution, but becomes finite for general complex phases.
The polar-factorized implementation avoids this phase-dependent inner approximation by construction.

The above validation focuses on the algorithmic accuracy of the circuit construction using ideal statevector simulations. As a complementary hardware-level test, we execute the polar-factorized and Trotterized circuits for individual excitation unitaries on quantum hardware in Appendix~\ref{app:appendixB}.

\section{Application I: VQE for the BH Molecule in a Magnetic Field}
\label{sec:application_BH}

In this section, we apply the proposed circuit construction to a complex-parameterized UCCSD ansatz in VQE calculations of the boron monohydride (BH) molecule in an external magnetic field. Despite its small size, BH is a closed-shell paramagnetic system for which electron correlation is important and which exhibits a pronounced nonlinear magnetic response in strong magnetic fields~\cite{Ruud1995,Tellgren2008}.
It therefore provides a simple yet nontrivial molecular testbed for magnetic-field-dependent electronic-structure calculations, in which the field gives rise to a complex-valued electronic Hamiltonian and allows us to examine the applicability of the proposed implementation.

\subsection{Molecular System and VQE Setup}
\label{subsec:BH_system}

\begin{figure}[H]
    \centering
    \includegraphics[height=5cm]{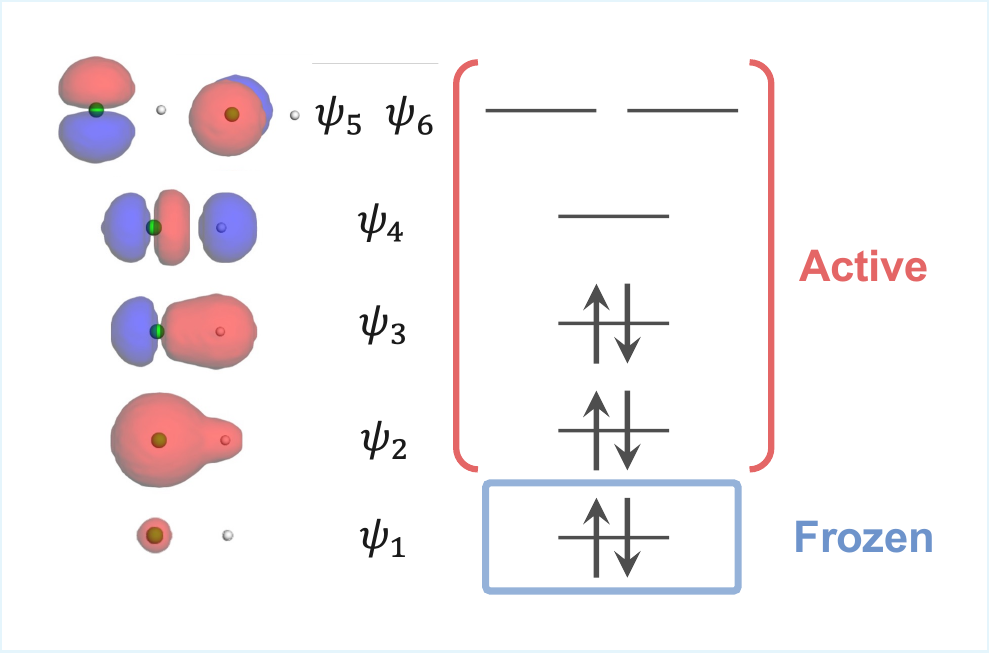}
    \caption{Molecular orbitals of BH at zero magnetic field ($B=0$). The lowest-energy core molecular orbital is frozen, leaving five spatial orbitals and four electrons in the active space.}
    \label{fig:BH_orbitals}
\end{figure}

The BH molecule has six electrons. Throughout this application, we use the STO-3G basis set, yielding six spatial molecular orbitals. The B--H bond length is fixed at $1.2352~\text{\AA}$, with the molecular axis aligned along the $z$ direction and a uniform external magnetic field applied perpendicular to it along the $y$ direction, $\mathbf{B}=B\mathbf{e}_y$.
We freeze the lowest-energy core molecular orbital together with its two electrons, leaving an active space of five spatial orbitals with four electrons, as illustrated in Fig.~\ref{fig:BH_orbitals}.

For a uniform magnetic field $\mathbf{B}$, we employ the symmetric gauge with the vector potential $\mathbf{A}(\mathbf{r})=\frac{1}{2}\mathbf{B}\times(\mathbf{r}-\mathbf{G})$, where $\mathbf{G}$ denotes the gauge origin, chosen at the boron nucleus, $\mathbf{G}=(0,0,0)$.
The orbital part of the nonrelativistic electronic Hamiltonian can be written in atomic units as~\cite{Tellgren2008,Stopkowicz2015}
\begin{align}
    \hat{H}(\mathbf{B})=\hat{H}_0
    +\sum_{i=1}^{N}\left[\frac{1}{2}\mathbf{B}\cdot\hat{\mathbf{L}}_i
    +\frac{1}{8}\left|\mathbf{B}\times(\mathbf{r}_i-\mathbf{G})\right|^2\right],
    \label{eq:hamiltonian_magnetic}
\end{align}
where the field-free electronic Hamiltonian is
\begin{align}
    \hat{H}_0=\sum_{i=1}^{N}\left[-\frac{1}{2}\nabla_i^2
    -\sum_{A=1}^{M}\frac{Z_A}{|\mathbf{r}_i-\mathbf{R}_A|}\right]
    +\sum_{i<j}^{N}\frac{1}{|\mathbf{r}_i-\mathbf{r}_j|}.
    \label{eq:hamiltonian_origin}
\end{align}
Here, $N$ and $M$ denote the numbers of electrons and nuclei, respectively, $\mathbf{r}_i$ and $\mathbf{R}_A$ are the positions of electron $i$ and nucleus $A$, and $Z_A$ is the nuclear charge. The orbital angular momentum of electron $i$ is defined as $\hat{\mathbf{L}}_i=(\mathbf{r}_i-\mathbf{G})\times\hat{\mathbf{p}}_i$, where $\hat{\mathbf p}_i=-i\nabla_i$ is the canonical momentum.
The spin-Zeeman contribution is omitted here because the calculations are restricted to the $M_S=0$ sector.

The kinetic angular momentum is defined as
\begin{align}
    \hat{\boldsymbol{\Lambda}}
    =\sum_{i=1}^{N}(\mathbf{r}_i-\mathbf{G})\times\left[\hat{\mathbf{p}}_i+\mathbf{A}(\mathbf{r}_i)\right].
    \label{eq:kinetic_angular_momentum}
\end{align}
In these calculations, we evaluate the expectation value of the kinetic angular momentum component along the applied magnetic field, $\langle\hat{\Lambda}_y\rangle$.

In a finite conventional atomic-orbital basis, the calculated values of physical observables can depend on the choice of gauge origin. We therefore evaluate the magnetic-field-dependent molecular integrals using gauge-including atomic orbitals (GIAOs), also known as London orbitals, which ensure gauge-origin invariance and faster basis set convergence in finite-basis calculations~\cite{Helgaker1991,Tellgren2008}. 
For the present calculations, the GIAO-based restricted Hartree-Fock (RHF) molecular orbitals and corresponding one- and two-electron integrals were generated using BAGEL (GitHub revision \texttt{ad8c7c8})~\cite{Shiozaki2018}. 

\begin{figure}[H]
    \centering
    \includegraphics[height=5cm]{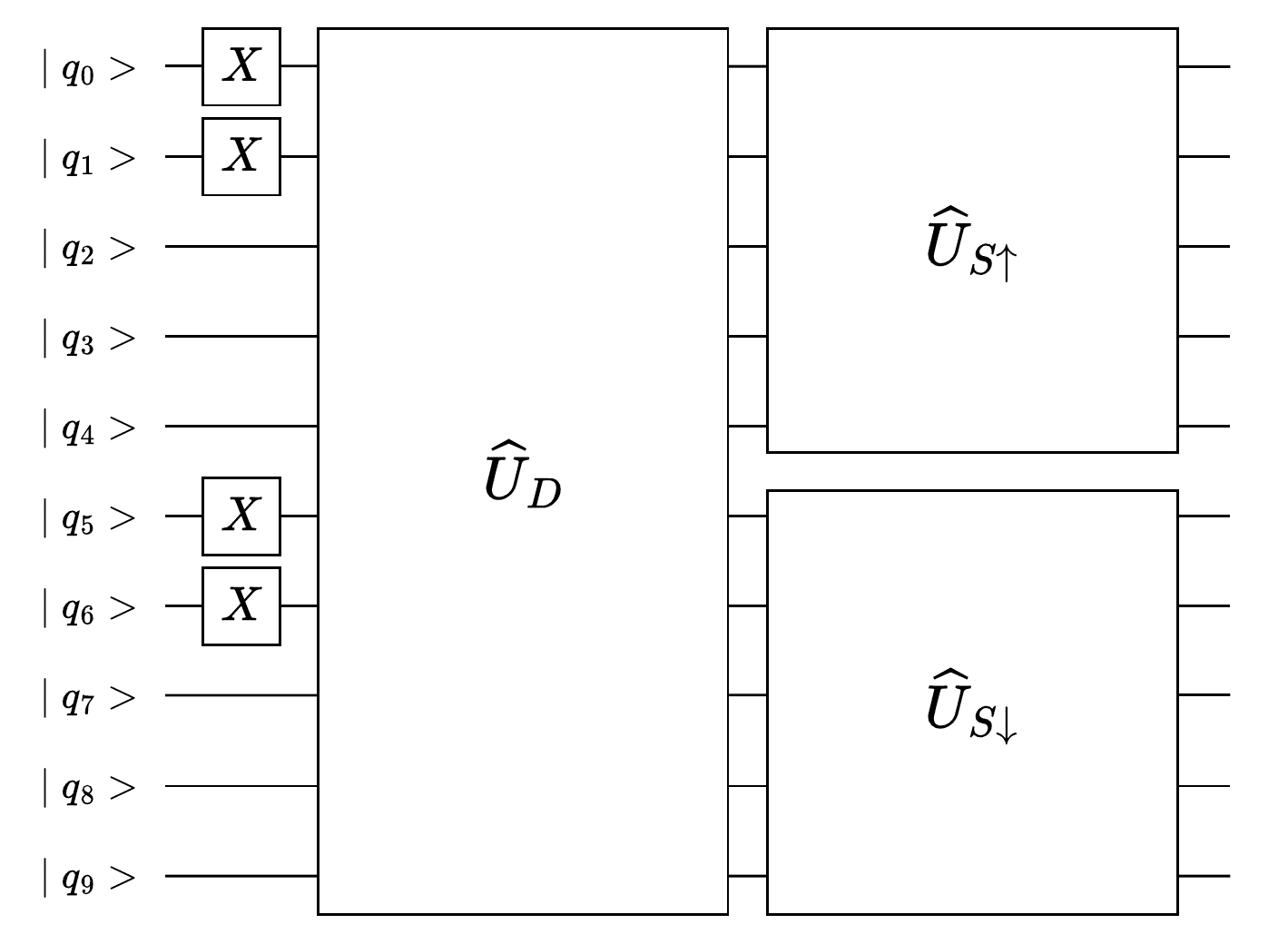}
    \caption{Schematic circuit structure of the complex-parameterized UCCSD ansatz used in the VQE calculations. The first five qubits encode the spin-up sector and the remaining five qubits encode the spin-down sector.}
    \label{fig:BH_VQE_ansatz}
\end{figure}

At each magnetic-field strength, the corresponding RHF orbitals are also used to define the reference determinant for the UCCSD calculation. For the active space, we construct a complex-parameterized UCCSD ansatz~\cite{Anand2022} including all spin-conserving occupied-to-virtual single and double excitations, resulting in 12 single and 42 double excitation operators. We denote the products of the spin-up single, spin-down single, and double excitation unitaries by $\hat{U}_{S\uparrow}$, $\hat{U}_{S\downarrow}$, and $\hat{U}_{D}$, respectively.
The spin orbitals were mapped to qubits in spin blocks, with the five spin-up orbitals assigned to the first five qubits and the five spin-down orbitals to the remaining five. Within each spin sector, the orbitals were ordered by increasing orbital index.
We prepare the parameterized trial state $\ket{\psi(\boldsymbol{\tau})}$ by applying these excitation unitaries to the Hartree-Fock reference state $\ket{\psi_{\mathrm{HF}}}$,
\begin{align*}
    \ket{\psi(\boldsymbol{\tau})} = \hat{U}_{S\uparrow} \hat{U}_{S\downarrow} \hat{U}_{D} \ket{\psi_{\mathrm{HF}}}
\end{align*}
where $\boldsymbol{\tau}$ denotes the set of complex variational parameters. The corresponding circuit structure is illustrated schematically in Fig.~\ref{fig:BH_VQE_ansatz}.

All quantum-circuit calculations were performed using a noiseless statevector simulator, and the variational parameters were optimized using the sequential optimization method~\cite{Yoshioka2022}.

\subsection{Results and Discussion}
\label{subsec:bh_result}

We performed VQE calculations over a range of magnetic-field strengths using two circuit realizations of the complex-parameterized UCCSD ansatz: the conventional implementation containing an inner Trotter decomposition, as described in Sec.~\ref{subsec:yordanov_circuit}, and the proposed exact implementation based on the polar factorization introduced in Sec.~\ref{subsec:polar_circuit}. 

In the present BH calculation, the optimized excitation amplitudes were found to be either purely real or purely imaginary. Consistent with the analysis in Sec.~\ref{subsec:numerical_validation}, the two circuit implementations therefore yielded nearly indistinguishable energies and observables over the entire magnetic-field range considered. For clarity, their results are represented by a single curve denoted as ``UCCSD'' in the following figures in this section.

Figure~\ref{fig:BH_energy_kin_ang_mo} shows the total energy and the kinetic angular momentum obtained with RHF, complex-parameterized UCCSD, and full configuration interaction (FCI) as functions of the magnetic-field strength ranging from $0$ to $0.450$ a.u. 
The reported quantities include contributions from both the frozen core and the active space. The UCCSD results closely follow the FCI results for both observables over the entire field range, whereas the HF results show appreciable deviations.
\begin{figure}[H]
    \centering
    \includegraphics[width=\linewidth]{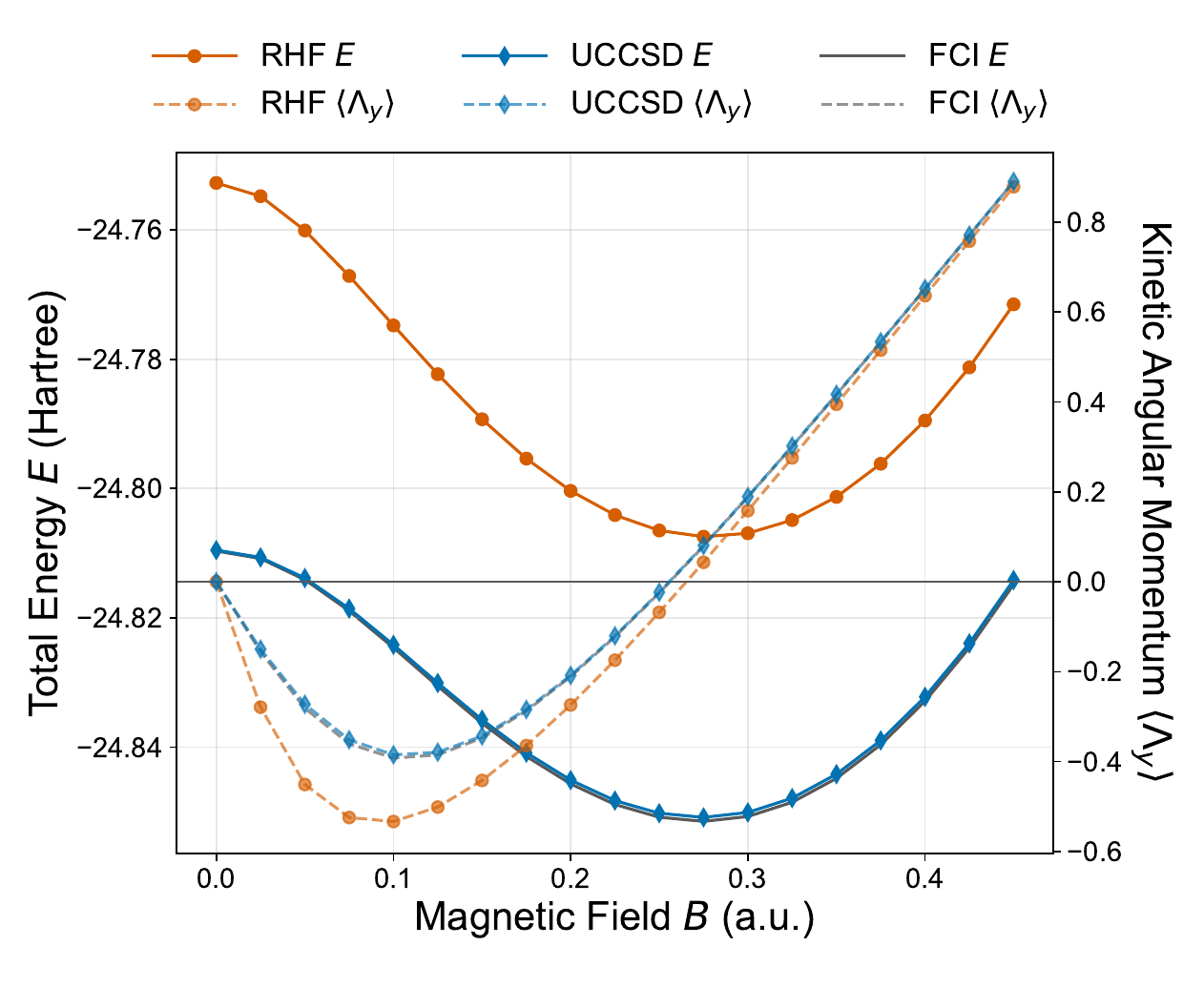}
    \caption{
    Total energy ($E$, solid lines) and kinetic angular momentum ($\braket{\Lambda_y}$, dashed lines) of the BH molecule as functions of the external magnetic-field strength, calculated using London orbitals.
    The UCCSD curve represents both the conventional inner-Trotterized implementation and the proposed polar-factorized implementation, whose optimized VQE results are nearly indistinguishable. HF and FCI results are shown for comparison.}
    \label{fig:BH_energy_kin_ang_mo}
\end{figure}

\begin{figure}[H]
    \centering
    \includegraphics[width=\linewidth]{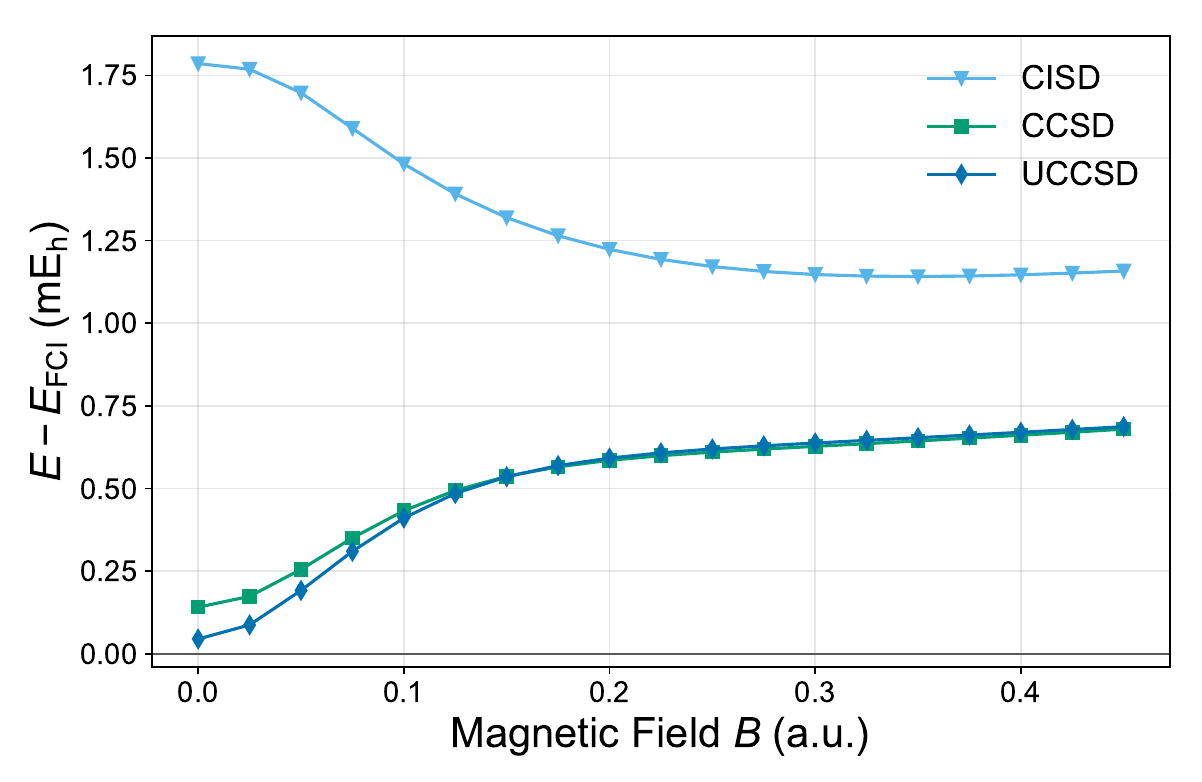}
    \caption{
    Energy deviations from FCI for CISD, CCSD, and UCCSD as functions of the external magnetic-field strength.
    The UCCSD results correspond to both circuit implementations discussed in the text, which yield nearly identical optimized energies.
    }
    \label{fig:BH_energy_difference}
\end{figure}

To compare the accuracy of the correlated methods quantitatively, Fig.~\ref{fig:BH_energy_difference} shows the deviations from FCI for configuration interaction with single and double excitations (CISD), coupled-cluster singles and doubles (CCSD), and UCCSD.
The UCCSD deviation remains below approximately $0.7~\mathrm{mE_h}$ throughout the investigated field range and is comparable to that of CCSD, while CISD shows a substantially larger deviation.
These results show that UCCSD reproduces the FCI energy with an accuracy comparable to CCSD for the present system.

Beyond the small quantitative deviations from FCI, UCCSD also reproduces the characteristic nonmonotonic magnetic-field dependence of the BH energy. As the field strength increases, the total energy initially decreases and
subsequently rises after passing through a minimum. This behavior is consistent with the strongly nonlinear magnetic response of BH and the transition from paramagnetic to diamagnetic behavior previously reported in strong magnetic fields~\cite{Tellgren2008,Tellgren2009}.
Within the present correlated calculations, the UCCSD results closely follow the corresponding FCI behavior for both the total energy and the kinetic angular momentum over the investigated field range.

\section{Application II: Orbital-Phase Invariance of Complex UCCSD for the H$_6$ Ring in a Magnetic Field}
\label{sec:application_H6}

As a second application, we examine the orbital-phase invariance of complex-parameterized UCCSD using an H$_6$ ring in an external magnetic field. Molecular orbitals are defined only up to arbitrary phase factors, and physical observables should therefore remain invariant under orbital rephasing. We assess this property by applying random orbital rephasings and comparing the proposed polar-factorized implementation with the conventional Trotterized implementation.

\subsection{H$_6$ Ring Model and VQE Characterization}
\label{subsec:h6_model}

\begin{figure}[H]
    \centering
    \includegraphics[height=5cm]{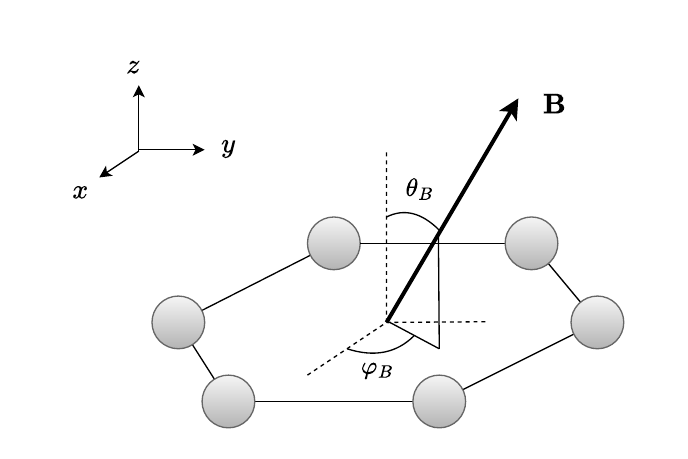}
    \caption{Geometry of the H$_6$ ring and orientation of the external magnetic field $\mathbf{B}$. The six hydrogen atoms form a regular hexagon in the $xy$ plane. The field strength is fixed at $|\mathbf{B}|=0.4123~\mathrm{a.u.}$, while the polar angle $\theta_B$, measured from the $z$ axis, is varied. The azimuthal angle is fixed at $\varphi_B=15^\circ$.}
    \label{fig:H6_model}
\end{figure}

We consider a planar H$_6$ ring consisting of six hydrogen atoms arranged at the vertices of a regular hexagon. The molecule is placed in the $xy$ plane, with the $z$ axis normal to the molecular plane, as illustrated in Fig.~\ref{fig:H6_model}. The ring is centered at the origin, with one hydrogen atom on the positive $x$ axis and a nearest-neighbor H--H distance of $2.4~\mathrm{Bohr}$. All electronic-structure calculations are performed using the STO-3G basis, yielding six spatial orbitals for the six-electron H$_6$ system.

In the present calculations, we fix the magnetic-field strength at $|\mathbf{B}|=0.4123~\mathrm{a.u.}$ and vary its direction by scanning the polar angle $\theta_B$ measured from the $z$ axis, while keeping the azimuthal angle $\varphi_B$ fixed at $15^\circ$.

As in Sec.~\ref{subsec:BH_system}, we use BAGEL to obtain the RHF molecular orbitals and corresponding one- and two-electron integrals using London (GIAO) orbitals for each magnetic-field orientation, with the resulting RHF determinants serving as the UCCSD reference states. We also adopt the same orbital and qubit ordering, noiseless statevector simulation, and sequential optimization scheme for VQE calculations.

\begin{figure}[H]
    \centering
    \includegraphics[width=\linewidth]{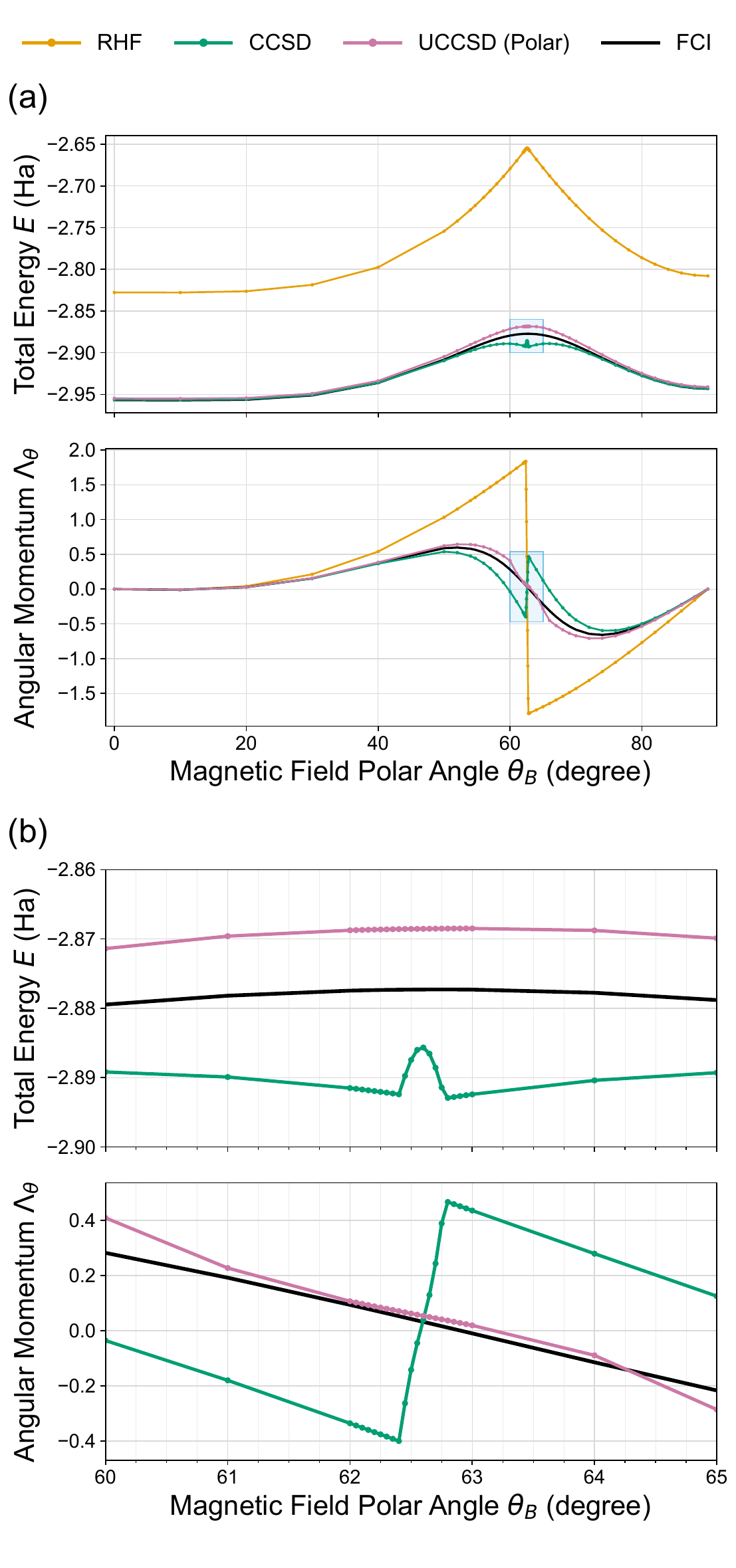}
    \caption{VQE results for the H$_6$ ring as functions of the magnetic-field polar angle $\theta_B$. Panel (a) shows the total energy and angular momentum obtained with RHF, CCSD, UCCSD (Polar), and FCI over the full angular range. Panel (b) shows enlarged views of the regions highlighted by the blue rectangles in panel (a), corresponding to $60^\circ \leq \theta_B \leq 65^\circ$, where the observables exhibit a noticeable change.}
    \label{fig:H6_vqe_result}
\end{figure}

We perform VQE calculations for the H$_6$ ring over a range of magnetic-field angles using a complex-parameterized UCCSD ansatz constructed with the proposed polar-factorized implementation.
We compare the resulting energies and kinetic angular momenta with those obtained from RHF, classical CCSD, and FCI calculations, as shown in Fig.~\ref{fig:H6_vqe_result}.

Around a magnetic-field angle of approximately $62.5^\circ$, the calculated observables exhibit a noticeable change, indicating a shift in the character of the ground state and suggesting an enhanced multi-reference character. The RHF energy exhibits kinks due to switches between self-consistent solutions, and CCSD shows irregular behavior in this region. In contrast, the UCCSD energy remains smooth despite these changes in the RHF reference determinant, suggesting reduced sensitivity to the choice of reference state after variational optimization. The UCCSD results also show better agreement with FCI for both the energy and the kinetic angular momentum, qualitatively and quantitatively.

We next use this H$_6$ system to examine whether the complex-parameterized UCCSD implementation preserves the invariance of physical observables under arbitrary rephasing of the molecular orbitals.

\subsection{Orbital Rephasing and Invariance of Complex UCC}
\label{subsec:orbital_phase_invariance}

Before turning to the numerical calculations, we first introduce the orbital-phase invariance of complex UCC.

Molecular orbitals are defined only up to arbitrary phase factors, and physical observables should therefore be independent of the chosen orbital-phase convention~\cite{Helgaker2000}.
When an orbital \(p\) is rephased by an arbitrary phase \(\phi_p\),
\begin{align*}
    \psi_p \rightarrow \tilde{\psi}_p = e^{i\phi_p}\psi_p,
\end{align*}
the corresponding fermionic creation and annihilation operators are transformed as
\begin{align*}
    \hat{a}_p^\dagger \rightarrow \tilde{a}_p^\dagger = e^{i\phi_p}\hat{a}_p^\dagger, \qquad
    \hat{a}_p \rightarrow \tilde{a}_p = e^{-i\phi_p}\hat{a}_p.
\end{align*}
For a complex-parameterized excitation operator, this orbital rephasing can be absorbed into the phase of the excitation amplitude by choosing the transformed amplitude $\tilde{\tau}$. Specifically, for a single excitation,
\begin{align}
    &\exp\left[\tau\tilde{a}_p^\dagger\tilde{a}_q - \tau^{*}\tilde{a}_q^\dagger\tilde{a}_p\right] 
    = \exp\left[\tilde{\tau}\hat{a}_p^\dagger\hat{a}_q - \tilde{\tau}^{*}\hat{a}_q^\dagger\hat{a}_p\right],
    \label{eq:orbital_rephasing_single}
\end{align}
where
\begin{align}
    \tilde{\tau} = e^{-i(\phi_q-\phi_p)}\tau.
    \label{eq:orbital_rephasing_tau}
\end{align}

The same argument applies to double excitations and therefore to the full complex-parameterized UCCSD ansatz.
Because the proposed polar-factorized implementation exactly realizes the complex excitation unitary, it preserves this orbital-phase invariance. This invariance is particularly important in magnetic-field
calculations employing London orbitals, where the phase
freedom of molecular orbitals extends beyond the sign
ambiguity of real-valued orbitals to arbitrary complex
phase factors. Ideally, quantum algorithms should not
introduce artificial dependence on such phase conventions.

\subsection{Random Orbital-Phase Test: Polar vs Trotter}
\label{subsec:random_test}

We perform a random orbital-phase test for the H$_6$ ring over the considered range of magnetic-field angles. For each angle, we fix the molecular orbitals and apply random phase factors to them according to
\begin{align*}
    C_{\mu p} \rightarrow \tilde{C}_{\mu p}
    = C_{\mu p} e^{i\phi_p},
\end{align*}
where $C_{\mu p}$ denotes the coefficient of atomic orbital $\mu$ in molecular orbital $p$ and $\phi_p$ is the phase assigned to orbital $p$. 

\begin{figure}[H]
    \centering
    \includegraphics[width=\linewidth]{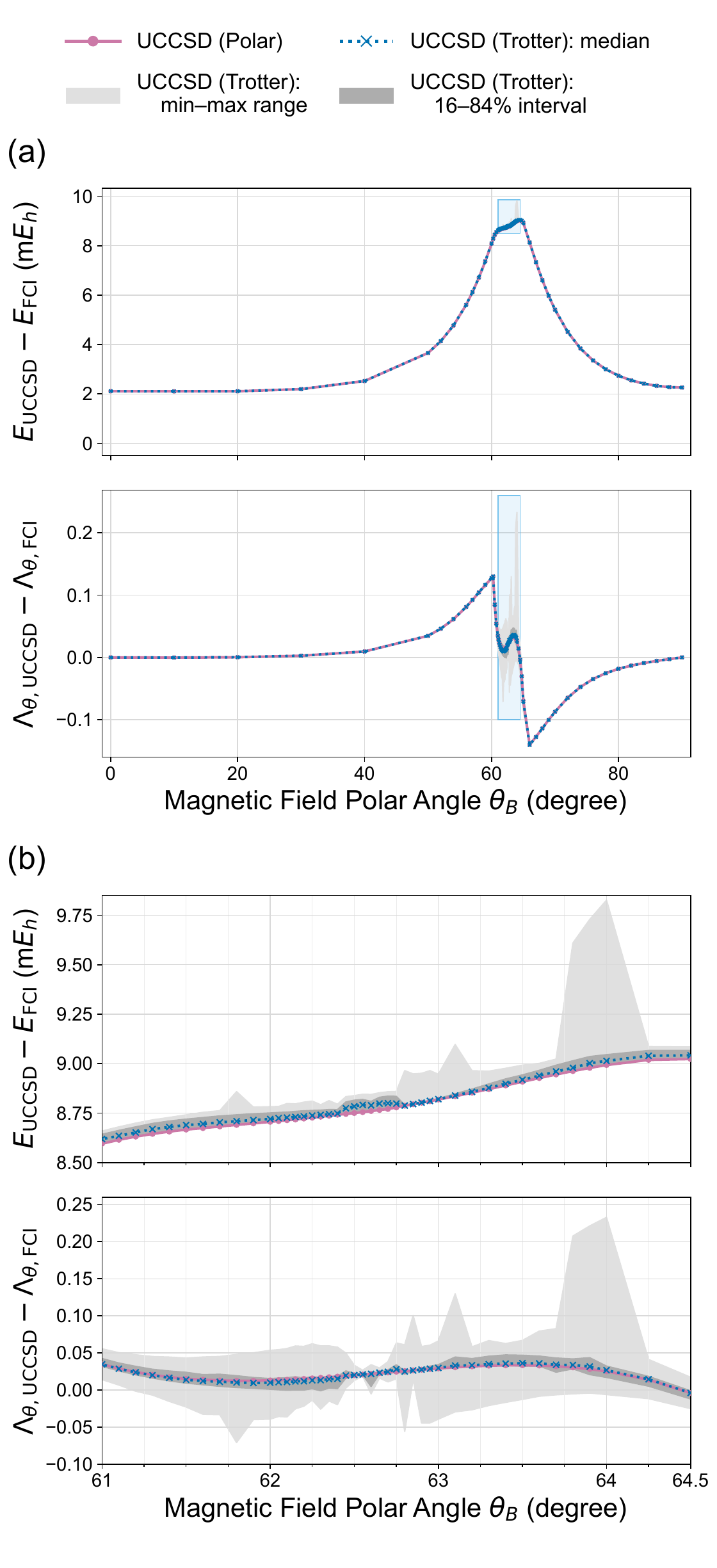}
    \caption{Random orbital-phase test for the H$_6$ ring.
    The 1024 random orbital-phase samples were generated by NumPy's PCG64 pseudorandom-number generator with seed 20260904 and reused at all magnetic-field angles. The upper panels show the UCCSD energy deviation from FCI, $E_{\mathrm{UCCSD}}-E_{\mathrm{FCI}}$, and the lower panels show the corresponding kinetic angular-momentum deviation, $\Lambda_{\theta,\mathrm{UCCSD}}-\Lambda_{\theta,\mathrm{FCI}}$.
    Panel (a) shows the results over the full angular range, while panel (b) enlarges views of the regions highlighted by the blue rectangles in panel (a), corresponding to $61^\circ \leq \theta_B \leq 64.5^\circ$.
    The solid pink line denotes UCCSD (Polar), the dotted blue line denotes the median of UCCSD (Trotter), and the shaded regions indicate the 16--84\% interval and the sampled min--max range of UCCSD (Trotter).
    }
    \label{fig:H6_random_phase_test}
\end{figure}

We generate 1024 sets of random orbital phases, setting $\phi_0=0$ and sampling the remaining five phases independently and uniformly from $[0,2\pi)$. For each spatial orbital, the same phase is applied to the corresponding spin-up and spin-down orbitals. The canonical zero-phase configuration is included separately, and the same phase samples are used at all magnetic-field angles. 
For each rephased orbital representation, we consistently transform the Hamiltonian and observable integrals and reoptimize the UCCSD parameters using VQE.
We evaluate the resulting UCCSD energies and kinetic angular momenta, comparing the proposed polar-factorized implementation described in Sec.~\ref{subsec:polar_circuit}, denoted as ``UCCSD (Polar),'' with the conventional Trotterized implementation described in Sec.~\ref{subsec:yordanov_circuit}, denoted as ``UCCSD (Trotter).''
Figure~\ref{fig:H6_random_phase_test} shows the deviations of the UCCSD energy and kinetic angular momentum from the corresponding FCI values.

UCCSD (Trotter) exhibits a phase-dependent spread in both the energy and kinetic angular momentum. In contrast, the UCCSD (Polar) results are essentially unchanged across the sampled orbital phases over the entire range of magnetic-field angles, satisfying the expected invariance. 
The spread in UCCSD (Trotter) is particularly pronounced around $\theta_B \simeq 61^\circ$--$64.5^\circ$, especially for the kinetic angular momentum, reflecting an artificial dependence on the orbital-phase convention introduced by the Trotterized implementation.

Orbital-phase dependence in VQE calculations using Trotterized UCCSD has also been reported by Sugisaki et al.~\cite{Sugisaki2024}. While their study considered Pauli-string Trotterization of the full UCCSD generator, we compare Trotterized and polar-factorized implementations of individual complex-parameterized excitation unitaries.

\section{Summary}\label{sec:summary}

In this work, we formulated a unified and exact circuit construction for complex-parameterized exponentiated skew-Hermitian operators of the form
\begin{equation*}
    \mathcal{U}_A(\tau)=\exp[\tau\hat{A}-\tau^{*}\hat{A}^{\dagger}], \qquad \tau\in\mathbb{C}, 
\end{equation*}
when there exists a Hermitian operator $\hat{N}$ satisfying $[\hat{N},\hat{A}]=\hat{A}$.
By writing $\tau=\theta e^{i\lambda}$, the complex phase is transferred to unitary conjugations generated by $\hat{N}$, while the magnitude is implemented by the corresponding real-parameter circuit.
For fermionic single- and double-excitation operators, these conjugations reduce to local $R_z$ rotations under the Jordan--Wigner transformation. The resulting polar-factorized implementation therefore extends existing real-parameter excitation circuits to complex parameters without an inner Trotter approximation.

Numerical evaluation of the operation fidelity confirmed that the proposed implementation reproduces the exact target unitary over the full complex phase range, whereas the first-order Trotterized implementation exhibits phase-dependent errors.
We then applied the construction to complex-parameterized UCCSD calculations for two molecular systems in external magnetic fields.
For the BH molecule, UCCSD reproduced the magnetic-field-dependent energy and kinetic angular momentum in close agreement with FCI, with an energy accuracy comparable to that of CCSD.
For the H$_6$ ring, the proposed implementation preserved orbital-phase invariance under arbitrary molecular-orbital rephasing, whereas the Trotterized implementation introduced a phase-dependent error in the calculated observables.

The present construction removes an implementation-level source of error within each  complex-parameterized excitation unitary, while the accurate and resource-efficient  representation of complex-valued many-electron states remains an ansatz-design challenge. Future work will explore how the present exact circuit construction can serve as a building block for developing more expressive and resource-efficient ansatzes for complex-valued electronic-structure problems, including larger and more strongly correlated systems. The extension of the polar factorization to non-unitary
transformations also opens up possibilities for
complex-parameterized non-unitary ansatzes, imaginary-time
quantum algorithms, and non-unitary basis
transformations~\cite{Zhu2025}, provided that
implementations of the corresponding real-parameter
non-unitary transformations are available.

\section*{Acknowledgements}
This research was supported in part by Grants-in-Aid for Scientific Research
(Grant Nos. JP21K18903, JP22H05025, and JP25K01688) from the Ministry
of Education, Culture, Sports, Science and Technology (MEXT) of Japan.
This research was also partially supported by MEXT Quantum Leap
Flagship Program (MEXT Q-LEAP) Grant Number JPMXS0118067246
and JST COI-NEXT Grant Number JPMJPF2221. This work was also partly supported by IBM-UTokyo lab and RIKEN TRIP initiative.
M. H. gratefully acknowledges financial support from the International Atomic Energy Agency through its Marie Skłodowska-Curie Fellowship Programme.
E. I. T. acknowledges financial support from the Research Council of Norway through the Hylleraas Centre for Quantum Molecular Sciences (CoE Grant No. 262695).

\section*{Data Availability}
The source code and numerical data supporting the findings of this study are openly available on GitHub at \url{https://github.com/QS-laboratory/eclair-qchem}.

%
\appendix
\section{Direct Pauli-string implementation of a complex-parameterized excitation unitary}
\label{app:appendixA}

In Sec.~\ref{subsec:yordanov_circuit}, we implement first-order Trotter approximations to the complex-parameterized excitation unitaries in Eqs.~\eqref{eq:single-excitation_complex} and~\eqref{eq:double-excitation_complex} using the efficient real-parameter excitation circuits proposed by Yordanov et al.~\cite{Yordanov2020}.
For comparison, we summarize here a direct Pauli-string implementation of the same first-order Trotterized excitation unitaries based on the generators defined in Eqs.~\eqref{eq:tki-def} and~\eqref{eq:tklij-def}.
For clarity, we focus on the single-excitation case below; the double-excitation case follows analogously.

We define the Jordan--Wigner parity string between qubits $i$ and $k$ as
\begin{equation}
    Z_{ik}:=
    \mathop{\bigotimes}\limits_{r=i+1}^{k-1} Z_r.
    \label{eq:parity-string}
\end{equation}
Under Jordan--Wigner transformation, the real- and
imaginary-parameter components in Eq.~\eqref{eq:tki-def} are mapped as

\begin{align}
    \hat a_k^\dagger\hat a_i - \hat a_i^\dagger\hat a_k
    &= -\frac{i}{2} Z_{ik}
    (X_iY_k - Y_iX_k),
    \label{single-ex-operator-real}\\
    i(\hat a_k^\dagger\hat a_i + \hat a_i^\dagger\hat a_k)
    &= \frac{i}{2} Z_{ik}
    (X_iX_k + Y_iY_k),
    \label{single-ex-operator-imag}
\end{align}

Using these mappings and the first-order Trotter decomposition between the real and imaginary components, the single-excitation unitary is written as
\begin{align}
    \mathcal{U}^{(sf)}_{ki}(\tau)
    &\approx
    U_{ki}^{(sf)}(\theta_1) V_{ki}^{(sf)}(\theta_2)
    \nonumber\\
    &=
    \exp\left[-i\frac{\theta_1}{2}Z_{ik}X_iY_k\right]
    \exp\left[i\frac{\theta_1}{2}Z_{ik}Y_iX_k\right]
    \nonumber\\
    &\qquad
    \exp\left[i\frac{\theta_2}{2}Z_{ik}X_iX_k\right]
    \exp\left[i\frac{\theta_2}{2}Z_{ik}Y_iY_k\right]
    \label{eq:uki-def-decomposed}
\end{align}
where $U_{ki}^{(sf)}(\theta_1)$ and $V_{ki}^{(sf)}(\theta_2)$ are the factors associated with the real and imaginary parts of $\tau$, respectively, as defined in Eqs.~\eqref{eq:u_single_def} and~\eqref{eq:v_single_def}.
Thus, a direct implementation of a single excitation requires four Pauli-string rotations. For a double excitation, the corresponding Jordan--Wigner mapping gives 16 Pauli-string rotations.

\begin{figure}[H]
    \centering
    \vspace{0.5cm}
    \includegraphics[height=2.5cm]{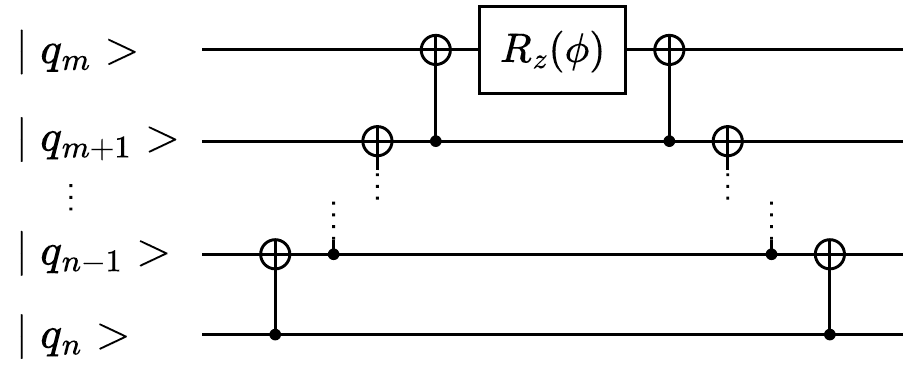}
    \vspace{0.5cm}
    \caption{CNOT-ladder construction for a multi-qubit $Z$-string rotation.}
    \label{fig:cnot_ladder}
\end{figure}

Each Pauli-string rotation can be implemented using single-qubit basis-change gates and a CNOT ladder. As illustrated in Fig.~\ref{fig:cnot_ladder}, a CNOT ladder implements a contiguous multi-qubit $Z$-string rotation of the form
\begin{equation}
    U_{\mathrm{ladder}}(\phi) =
    \exp\left[i\phi\mathop{\otimes}\limits_{r=m}^{n}
    Z_r\right].
\end{equation}
For a $Z$ string extending from qubit $m$ to qubit $n$, the ladder contains $2(n-m)$ CNOT gates.

\begin{figure}[H]
    \centering
    \vspace{0.5cm}
    \includegraphics[width=\linewidth]{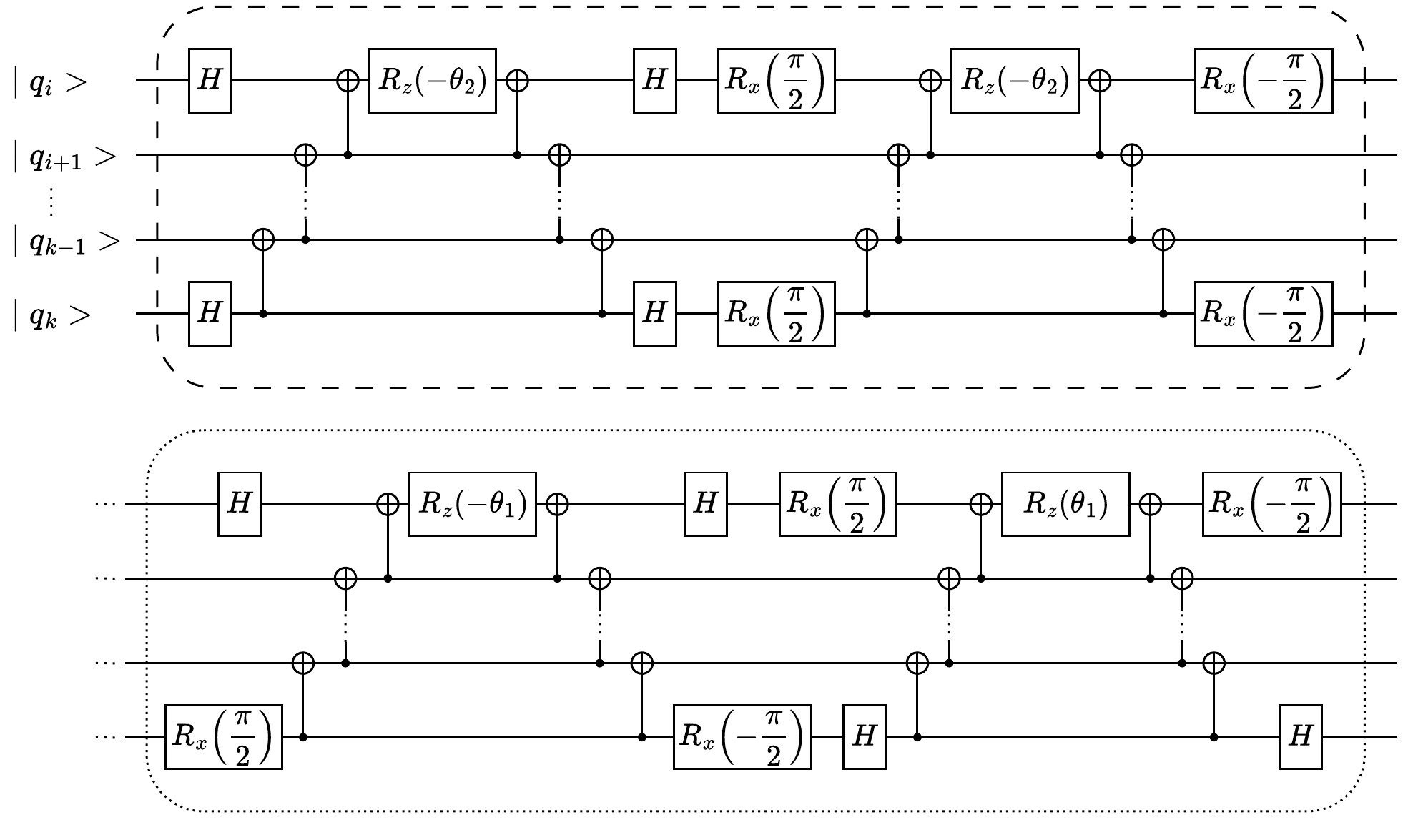}
    \vspace{0.5cm}
    \caption{Direct Pauli-string implementation of a complex-parameterized single excitation from qubit $i$ to qubit $k$. The subcircuits corresponding to $U_{ki}^{(sf)}(\theta_1)$ and $V_{ki}^{(sf)}(\theta_2)$ are enclosed by dotted and dashed lines, respectively.}
    \label{fig:qc_trotter_single_general}
\end{figure}

The Pauli-string rotations in Eq.~\eqref{eq:uki-def-decomposed}, which contain $X$ and $Y$ operators in addition to the Jordan-Wigner $Z$ string, can be implemented using CNOT ladders together with appropriate single-qubit basis-change gates.
The resulting circuit for a single fermionic excitation from qubit $i$ to qubit $k$ is shown in Fig.~\ref{fig:qc_trotter_single_general}.

The direct implementation therefore requires four CNOT ladders for a single excitation. For a double excitation, the Jordan--Wigner mapping yields 16 Pauli-string rotations and hence 16 CNOT ladders.
Compared with the efficient construction in Sec.~\ref{subsec:yordanov_circuit}, this direct implementation therefore incurs substantially larger two-qubit-gate overhead.

\section{Hardware Validation of Complex-Parameterized Excitation Unitaries}
\label{app:appendixB}

In Sec.~\ref{subsec:numerical_validation}, we numerically characterized the intrinsic accuracy of the Trotterized and polar-factorized circuit constructions using ideal statevector simulations. Here, we instead demonstrate their execution on quantum hardware. Representative single- and double-excitation circuits were executed on the IBM Quantum backend \texttt{ibm\_kawasaki}, based on the Heron r2 processor. We consider the Trotterized UCC implementation introduced in Sec.~\ref{subsec:yordanov_circuit} and the polar-factorized implementation proposed in Sec.~\ref{subsec:polar_circuit}.

The parameter for each implementation was chosen independently so that the corresponding noiseless circuit yielded equal populations of the initial and excited determinants.
For the Trotterized implementation, we set $(\theta_1,\theta_2)=(\pi/4,\pi/4)$, following the notation of Sec.~\ref{subsec:yordanov_circuit}. This gives the phase $\lambda=\pi/4$, at which the fixed-magnitude analysis in Fig.~\ref{fig:operation_fidelity} shows its largest phase-dependent Trotter deviation.
For the polar-factorized implementation, we used $(\lambda,\theta)=(\pi/2,\pi/4)$, with $\tau=\theta e^{i\lambda}$ as defined in Sec.~\ref{subsec:polar_circuit}.
The hardware results therefore assess how accurately each circuit reproduces this common ideal $50/50$ computational-basis distribution. Starting from the initial determinant $\ket{00110011}$, the ideal single- and double-excitation circuits produce equal populations of the initial determinant and the corresponding excited determinants $\ket{00110110}$ and $\ket{01100110}$, respectively.

\begin{figure}[H]
    \centering
    \includegraphics[width=\linewidth]{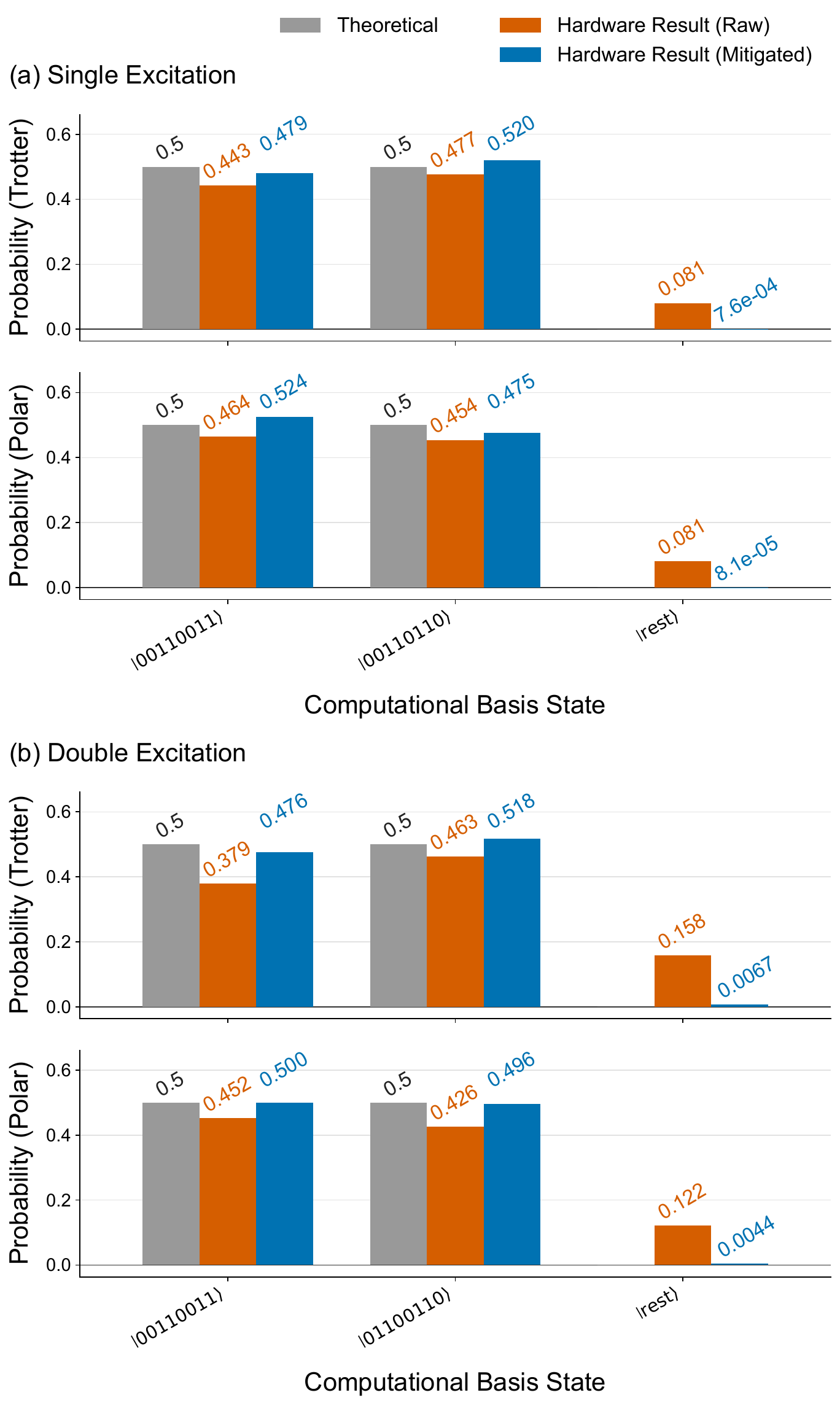}
    \caption{Hardware validation of the complex-parameterized fermionic excitation circuits on the IBM Heron r2 processor (\texttt{ibm\_kawasaki}).
    The upper and lower rows show the results obtained using the Trotterized and polar-factorized implementations. Panels (a) and (b) correspond to the single excitation $0_\alpha\rightarrow2_\alpha$ and the double excitation $(0_\alpha,0_\beta)\rightarrow(2_\alpha,2_\beta)$, respectively.
    Gray bars indicate the ideal probabilities obtained from noiseless statevector simulations of the corresponding circuits, while the orange and blue bars indicate the raw and mitigated hardware probabilities. The remaining computational-basis states are grouped as $\ket{\mathrm{rest}}$.}
    \label{fig:hardware_validation}
\end{figure}

The hardware experiments were performed on September 22, 2026, using Qiskit 2.1.2, Qiskit Aer 0.17.1, and Qiskit IBM Runtime 0.41.1. All circuits were transpiled at optimization level 3 with a transpiler seed of 42 using a common initial layout. The logical-to-physical mapping was $(q_0,\ldots,q_7)\mapsto(12,9,18,52,10,8,11,124)$, and all operations remained within this fixed qubit set. The median CZ-gate error over the couplers used was $8.64\times10^{-4}$, and the median readout error of the selected qubits was $5.0\times10^{-3}$. Each circuit was executed with 4096 shots. We applied XpXm dynamical decoupling, M3 readout mitigation calibrated with 4096 shots, and post-selection~\cite{Cai2023}.
Figure~\ref{fig:hardware_validation} shows the raw and mitigated hardware distributions, together with the ideal probabilities obtained from noiseless statevector simulations.

For the single excitation, both implementations reproduce the ideal $50/50$ distribution well after error mitigation, yielding $0.479/0.520$ for the Trotterized circuit and $0.524/0.475$ for the polar-factorized circuit. Both transpiled circuits contain 12 CZ gates.

For the double excitation, the polar-factorized circuit shows closer agreement with the ideal distribution. The mitigated probabilities are $0.476/0.518$ for the Trotterized circuit and $0.500/0.496$ for the polar-factorized circuit. The corresponding transpiled circuits contain 56 and 36 CZ gates, respectively. 

Thus, under the present benchmark settings, the polar-factorized implementation shows closer agreement with its ideal target distribution for the double excitation, while requiring fewer transpiled two-qubit gates. 
Broader benchmarking across devices, qubit mappings, and calibration conditions will be useful for assessing the hardware-level performance of the two implementations more systematically.

\bibliography{ref}


\end{document}